\documentclass[preprints,article,accept,moreauthors]{Definitions/mdpi}

\firstpage{1} 
\pubvolume{1}
\issuenum{1}
\articlenumber{0}
\pubyear{2026}
\copyrightyear{2026}
\datereceived{ } 
\daterevised{ } 
\dateaccepted{ } 
\datepublished{ } 
\pdfoutput=1 

\usepackage{lipsum}
\usepackage{amsmath,amsfonts,amsthm}
\usepackage{algorithm}
\usepackage{array}
\usepackage{textcomp}
\usepackage{stfloats}
\usepackage{url}
\usepackage{verbatim}
\usepackage{graphicx}

\usepackage{mwe} 
\usepackage{amsmath, multirow, graphicx, algorithm, algpseudocode}

\Title{Improving DiskANN Search Throughput with Residual Quantization, Query-Dependent Entry Points, and Block Reuse}

\Author{Denis Zubarev \textsuperscript{1}\orcidA{}, Dmitry Devyatkin \textsuperscript{1,}*\orcidB{}, Sergey Volkov\textsuperscript{1}\orcidC{} Alexander Naumchev\textsuperscript{2}\orcidD{}  and Ilya Sochenkov \textsuperscript{1,3,4}\orcidE{}}
 
\AuthorNames{Denis Zubarev, Dmitry Devyatkin, Sergey Volkov, Alexander Naumchev and Ilya Sochenkov}

\address{%
\textsuperscript{1} \quad Federal Research Center “Computer Science and Control” of the Russian Academy of Sciences, 44-2, Vavilova st., Moscow, 119333, Russia; dzubarev@frccsc.ru (D.Z.); ddevyatkin@frccsc.ru (D.D.); svolkov@frccsc.ru (S.V.); isochenkov@frccsc.ru (I.S.) \\
\textsuperscript{2} \quad Novosibirsk State University, ul. Pirogova 1, Novosibirsk 630090, Russia; a.naumchev@g.nsu.ru \\ 
\textsuperscript{3} \quad Lomonosov Moscow State University, GSP-1 Leninskie Gory, Moscow, 119991, Russia; isochenkov@frccsc.ru \\
\textsuperscript{4} \quad Institute for Information Transmission Problems of the Russian Academy of Sciences (Kharkevich Institute), 19 build.1, Bolshoi Karetny per., Moscow, 127051, Russia; isochenkov@frccsc.ru  
} 

\corres{Correspondence: ddevyatkin@frccsc.ru;}

\abstract{
    DiskANN enables approximate nearest neighbor search on datasets that exceed main memory capacity by storing the search graph on disk.
    We present a set of complementary extensions to DiskANN to improve search throughput, with a focus on offline batch processing.
    We combine residual quantization, which improves candidate distance estimates without increasing the per-vector code size, with query-dependent entry points that allow search to bypass the initial traversal from a medoid.
    We also implement locality-aware block placement and two strategies for reusing retrieved nodes: query-local caching and immediate neighborhood expansion.
    We add support for larger blocks and additional lightweight on-disk vector codecs to fit more nodes per block and increase opportunities for reuse.
    We integrate asynchronous I/O into the search loop to help offset the additional computational cost by overlapping traversal with disk reads.
    We evaluate combined configurations against corresponding DiskANN baselines on four datasets containing up to one billion vectors, using graphs constructed with Vamana and CAGRA.
    Even with the original disk layout, the enhanced traversal configuration reduces logical reads per query by approximately 15–44\%.
    At dataset-specific recall@10 targets, the selected configurations achieve 1.45–3.11x the throughput of their baselines on Vamana-built graphs and 1.56–3.63x on CAGRA-built graphs.
    We publicly release our implementation, benchmark framework, configurations, and experimental results.
}


\begin{document}

\section{Introduction}
Approximate nearest neighbor search has become one of the most important components of modern artificial intelligence systems. This technology is used everywhere: from internet search engines, which must process trillions of documents, to recommendation systems that find similar products or content for millions of users. With the emergence of large-scale language models and retrieval-augmented generation (RAG) search systems in recent years, the need for efficient vector search has grown to unprecedented proportions.

The advent of the DiskANN algorithm made it possible to overcome one common limitation of classical nearest neighbor search algorithms: they assume that the entire index can fit in the computer's RAM ~\cite{Jayaram2019}. This works well for relatively small datasets containing tens or hundreds of millions of vectors. But when dealing with billions or trillions of data points, the memory requirements become difficult to achieve. DiskANN uses a hybrid approach, storing compressed vectors in memory and the full index on inexpensive solid-state drives.

DiskANN is organized using a multi-tiered storage principle. The computer's RAM, which is extremely fast, stores compressed versions of all data vectors. Compression occurs using a method called product quantization \cite{Jegou2010}. The solid-state drive, which is slower than RAM but much cheaper and can store hundreds of times more data, stores the original vectors. It stores uncompressed full versions of all vectors and, more importantly, a graph that describes the neighborhoods between all these vectors. This graph is central to DiskANN's disk-based strategy. The graph can handle very large datasets because it doesn't need to be entirely stored in RAM during or after construction.
The graph is constructed as follows:
\begin{enumerate}
    \item \textbf{Random initialization.} Each data point (vector) is represented as a node in the graph. In the original Vamana algorithm, these nodes are initially connected to randomly selected neighbors, forming a sparse directed graph.
    \item The graph is subjected to an \textbf{optimization process} to make it more efficient for searching:
    \begin{enumerate}
        \item \textbf{Neighbor search.} For each node, the algorithm uses its vector as a query and iteratively traverses the current graph to collect candidate neighbors.
        \item \textbf{Edge pruning.} Vamana selects outgoing edges from these candidates, pruning redundant connections based on distances while retaining both local and longer-range connections useful for navigation.
        \item \textbf{Reverse edges.} The node is added to each selected neighbor's set of out-neighbors, which is pruned again if necessary.
    \end{enumerate}
\end{enumerate}
The parameter $R$ bounds each node's final out-degree, \texttt{LB} controls the search queue capacity during construction, and $\alpha$ controls the pruning criterion.
\begin{figure}[!t]
\centering
\includegraphics[width=0.75\linewidth]{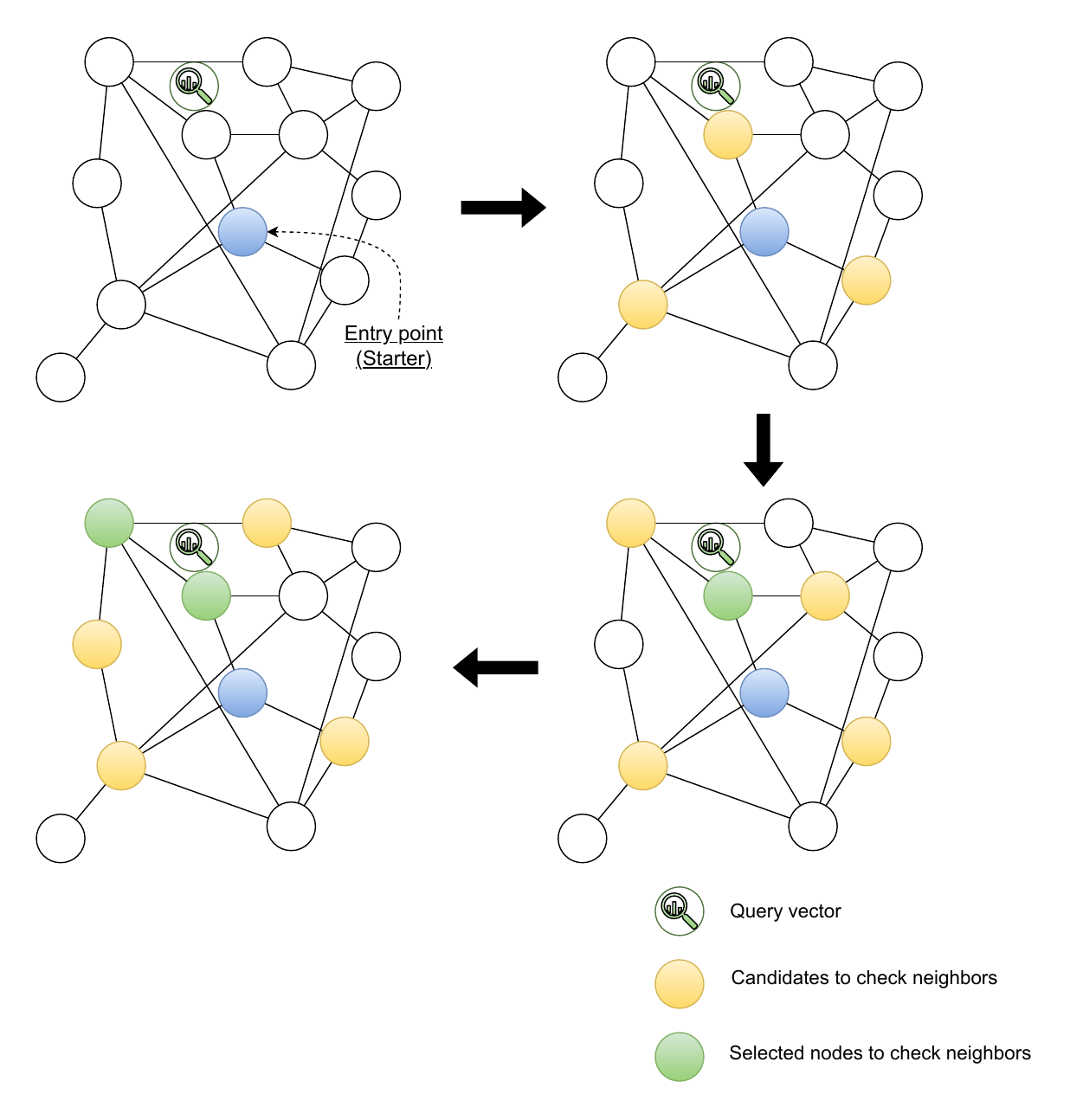}
\caption{Illustration of the DiskANN search algorithm.}
\label{DISKANN_search}
\end{figure}
Once the index has been built (Vamana graph on disk and PQ codes in memory), DiskANN performs an ANN search as follows (Figure \ref{DISKANN_search}):
\begin{enumerate}
    \item \textbf{Query and entry point.} A query vector is specified to search for nearest neighbors. DiskANN starts from the selected entry point (starter) in the Vamana graph. This is often a node located near the global centroid (the average of all vectors).
    \item \textbf{Candidate expansion.} Starting from the entry point, DiskANN maintains a bounded search queue ordered by approximate query distances computed using in-memory PQ codes. At each iteration, it selects the closest unexpanded candidates and retrieves their neighborhoods and original vectors from SSD.
    \item \textbf{Neighbor search.} Newly discovered neighbors are inserted into the search queue, retaining the most promising candidates. Expanded nodes are marked as processed, and their on-disk-vector distances to the query are recorded for final ranking.
    \item \textbf{Termination and ranking.} Expansion continues until the search queue contains no unexpanded nodes. The expanded nodes are then ranked by their on-disk-vector distances, and the requested number of nearest neighbors is returned.
\end{enumerate}

We extend the C++ implementation of DiskANN to improve throughput for offline batch search.
Our main evaluation compares combinations of extensions at a common recall@10 target for each dataset rather than isolating the effect of every optimization.
Selected additional comparisons and preliminary experiments explain the design choices and illustrate their trade-offs.
Our main contributions are:
\begin{itemize}
    \item \textbf{Traversal guidance.}
          We use residual quantization (RQ) to rank candidates within the same per-vector code budget as the baseline.
          To bypass the initial traversal from a medoid, we initialize the search queue with nodes assigned to several centroids near the query.
          For each centroid, our assignment algorithm favors nearby nodes with little overlap among their graph neighborhoods.
          Batched query preparation makes the additional computation practical using optimized matrix multiplication on either a CPU or a GPU.
          Graph traversal remains on the CPU.
    \item \textbf{Locality-aware block access.}
          We group graph neighbors into disk blocks and implement two ways to reuse the additional nodes retrieved by each read:
          cache them for later use within the query or immediately expand the neighborhoods of promising nodes.
          We add support for larger blocks and additional lightweight on-disk vector codecs to fit more nodes per block.
          We integrate asynchronous I/O into the search loop so that workers can process retrieved nodes while other reads remain outstanding.
    \item \textbf{Experimental evaluation.}
          On four datasets with up to one billion vectors, we compare each enhanced configuration with a DiskANN baseline using the same graph.
          Even with the original disk layout, the combination of RQ, query-dependent entry points, batched preparation, and asynchronous I/O reduces logical reads per query by approximately 15--44\%.
          At 40 workers and beam width 2, the largest gains occur on text2image, where mean throughput reaches $3.11\times$ the baseline on Vamana-built graphs and $3.63\times$ on CAGRA-built graphs.
          We release our modified C++ implementation as a standalone repository, together with the benchmark framework, experiment configurations, and detailed results.
\end{itemize}
We measure offline throughput: the queries are available before search begins, so workers need not wait for requests to arrive.
The same approach supports online processing by dynamically batching independently arriving queries,
although our benchmarks do not include batch-formation latency.

Section~\ref{sec:methods} describes the search pipeline, including residual quantization, query-dependent entry points, locality-aware block layout and reuse, and asynchronous I/O.
Section~\ref{sec:experiments} specifies the datasets, hardware, graph construction, search configurations, and measurement protocol.
Sections~\ref{sec:results-guidance}--\ref{sec:results-combined} examine traversal guidance and block reuse, then report the throughput gains of the combined configurations over the DiskANN baselines on both graph builders.
Section~\ref{sec:results-async} examines asynchronous I/O and search concurrency, and Sections~\ref{sec:benchmark-stability}--\ref{sec:build-time} cover SSD variability and index construction costs.
The appendices provide additional dataset and hardware details and report preliminary experiments on graph construction, quantization, and entry-point selection.

\section{Related Work}
\label{sec:related-work}

DiskANN~\cite{Jayaram2019} supports large-scale approximate nearest
neighbor search by storing compressed vectors in memory and full
vectors with graph adjacency lists on SSD.
Its extensions address several practical requirements.
FreshDiskANN~\cite{Singh2021} supports streaming updates,
OOD-DiskANN~\cite{Jaiswal2022} improves search for out-of-distribution
queries, and Filtered-DiskANN~\cite{Gollapudi2023} supports attribute
filters.
IP-DiskANN~\cite{Xu2025} updates the graph in place without batch
deletion consolidation.
DistributedANN~\cite{Adams2025} distributes a single logical graph
across multiple machines.
LM-DiskANN~\cite{Pan2023} and AiSAQ~\cite{Tatsuno2024} reduce memory
requirements by moving compressed vectors to SSD.
Our work focuses on a different goal: improving single-node search
throughput at matched recall.

\paragraph{Entry points and disk layout.}
DiskANN++~\cite{Ni2023} combines query-dependent entry points,
graph reordering, and asynchronous page search.
It selects representative base vectors near cluster centroids
and chooses the representative closest to each query.
Starling~\cite{Wang2024Starling} uses a sampled in-memory graph
to find entry points.
It also places graph neighbors in the same disk block
and processes multiple points from each block.
These studies show that both entry-point selection and block-level
processing can reduce disk access.

More recent methods further improve disk layout.
MARGO~\cite{Yue2025MARGO} gives priority to graph edges that are
important for monotonic search paths.
PageANN~\cite{Kang2025PageANN} introduces page-aligned graph nodes,
so its changes go beyond reordering individual records.
GPS~\cite{Yin2026GPS} caches adjacency lists and stores neighbors'
adjacency lists together with each vector.
VeloANN~\cite{Zhao2026VeloANN} combines affinity-based placement,
compressed variable-size records, record-level buffering,
and cache-aware search.

The November 2026 HyperPage preprint~\cite{Zhang2026HyperPage}
uses logged search traces to learn a disk layout for a given
cache budget.
It also distinguishes two cases.
With buffered reads, the layout can reduce I/O without changing
the search path.
With page search, the layout can also change which points
the search visits.
Our work makes a related distinction between caching block points
for later expansion and expanding them immediately.
We also study larger logical blocks and the additional computation
needed to process their contents.

\paragraph{GPU acceleration and quantization.}
GGNN~\cite{Groh2022} uses GPUs for graph construction and search.
BANG~\cite{Khan2024} supports billion-scale datasets by keeping
compressed vectors on the GPU and fetching graph neighborhoods
from host memory.
It therefore differs from systems that traverse a graph stored
on SSD.
FlashANNS~\cite{Xiao2025}, introduced in 2025 and revised in 2026,
performs graph-search computation on the GPU.
It overlaps computation with SSD access through a
dependency-relaxed asynchronous pipeline.
It also adapts SSD access and graph degree to the hardware.

Our implementation keeps the per-vector codes and graph traversal on the CPU.
A GPU can optionally prepare batches of queries.

Recent studies also examine how quantization interacts with search.
The November 2026 Ginger preprint~\cite{Salwasser2026Ginger}
combines nested low-bit quantization, SIMD graph navigation,
and higher-precision re-ranking.
However, it targets in-memory search rather than SSD access.
The October 2026 RaBitQ-SSD preprint~\cite{Xu2026RaBitQSSD}
splits quantized codes between DRAM and SSD.
It uses probabilistic pruning and asynchronous reads
in an IVF-based architecture.
The November 2026 TriVS preprint~\cite{Chen2026TriVS}
uses progressively refined in-memory codes to filter candidates
before reading exact vectors from disk.
It avoids disk-based vector-graph traversal.
These methods provide relevant alternatives, but they are not
direct extensions of DiskANN.
Our work retains disk-based graph traversal and studies whether
more accurate RQ distances reduce I/O enough to justify
their additional computational cost.

\paragraph{Asynchronous I/O and data reuse.}
PipeANN~\cite{Guo2025PipeANN} overlaps computation and I/O across
search steps and adapts search width.
FlashANNS~\cite{Xiao2025} overlaps SSD access with GPU computation,
while VeloANN~\cite{Zhao2026VeloANN} uses query coroutines
with asynchronous I/O.
Our implementation uses \texttt{io\_uring}.
It processes completed reads and submits reads for newly discovered
candidates while earlier requests remain outstanding.
Thus, asynchronous execution is part of our implementation,
rather than a new principle introduced by this work.

The October 2026 CoWalk preprint~\cite{Liang2026CoWalk}
shares page reads across semantically related queries.
Each query can also evaluate vectors fetched for other queries
in the batch.
In contrast, our block reuse operates within each query.
Our GPU batching does not require related queries.

\paragraph{Positioning of this work.}
Previous studies already combine several I/O optimizations.
In particular, OctopusANN~\cite{Li2026OctopusANN} evaluates
memory layout, disk layout, and search scheduling.
It also studies interactions between page shuffle and page search.
We instead evaluate configurations that combine RQ-guided traversal,
query-dependent entry points, and block reuse in a search pipeline.

We prepare RQ lookup tables and select centroids on the GPU,
while graph traversal remains on the CPU.
For each centroid, we select multiple starters by considering
both vector distance and graph-neighborhood overlap.
At search time, several nearby centroids contribute starters.
For disk access, we compare caching block points for later use
with immediate expansion controlled by a queue-dependent
distance filter.
We study these policies together with locality-aware placement
and larger logical blocks.

We compare the resulting configurations with the corresponding DiskANN baselines
at a common recall target for each dataset.
This work is not intended as a claim of superiority over individual competitor systems such as DiskANN++, Starling, MARGO, etc. Those systems each introduce a specific architectural change and are evaluated under their own hardware, storage, and workload assumptions.

\section{Methods}
\label{sec:methods}

\subsection{Residual quantization for graph traversal}
\label{sec:faiss}

We use residual quantization (RQ) for the in-memory codes that guide graph traversal.
Unlike product quantization (PQ), which concatenates codewords from disjoint subvectors,
RQ represents a vector as a sum of full-dimensional codewords.
Our implementation uses 8-bit codebook indices and one additional byte for the quantized norm.

We selected RQ based on preliminary experiments with the Faiss implementations of PQ, RQ,
local search quantization (LSQ), and their product variants (PRQ and PLSQ).
RQ achieved among the highest recall values in these experiments, while LSQ incurred substantially higher training and encoding costs.
The product variants reduced computational cost but generally provided lower recall than RQ.
Detailed configurations and results are given in Appendix~\ref{app:faiss}.
At comparable recall@10, RQ required fewer disk reads per query than PQ in eight of the nine tested combinations of dataset and code size,
but unbatched CPU RQ had lower throughput than plain PQ in four of the nine comparisons (Table~\ref{tab:faiss-rq-pq}). At those same operating points, batched RQ with unpacked codes surpassed plain PQ in three of the four cases (Table~\ref{tab:faiss-rq-batched}).

\begin{figure}[!t]
\centering
\includegraphics[width=\linewidth]{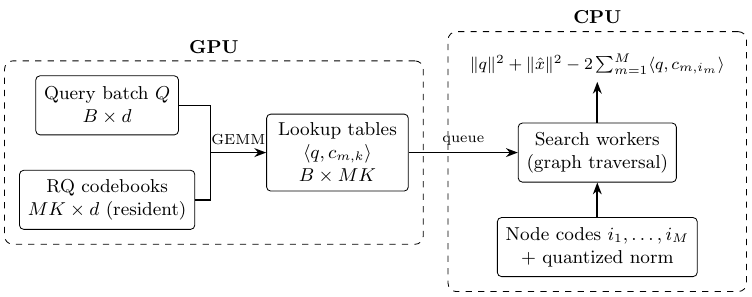}
\caption{Illustration of batched RQ distance computation on the GPU and CPU.}
\label{RQ_GPU}
\end{figure}

For $M$ 8-bit codebook indices and vector dimension $d$, RQ stores $256dM$ codebook components, compared with $256d$ for PQ.  
Preparing an RQ lookup table requires inner products with $256M$ full-dimensional codewords.  
Stacking $B$ queries as rows turns the lookup-table calculation into one dense matrix multiplication (GEMM) between the query matrix and the transposed codebook matrix.
An optimized CPU or GPU GEMM can compute the same tables.
In the main experiments we use the GPU for this step (Fig.~\ref{RQ_GPU}) and keep the codebook resident there across batches.
We unpack the Faiss codebook indices and quantized norms into separate \texttt{uint8\_t} arrays before search.
These arrays remain resident in CPU memory for direct access during traversal.
A GPU is optional at search time: the CPU path can use an optimized BLAS implementation, including AVX-512 GEMM kernels on supported hardware.
Lookup-table preparation and CPU graph traversal run in parallel:
prepared queries and their lookup tables are placed in a queue consumed by search workers.
During traversal, workers approximate squared $L_2$ distances using the in-memory RQ codes and lookup tables.
For a query $q$ and reconstructed vector $\hat{x}$, the squared $L_2$ distance is
\[
  \|q - \hat{x}\|^2 = \|q\|^2 + \|\hat{x}\|^2 - 2\langle q,\hat{x}\rangle .
\]
Summing the table entries selected by a node's codes yields the inner-product term $\langle q,\hat{x}\rangle$.
The squared norm $\|\hat{x}\|^2$ is approximated using the quantized norm stored with the codes.

\subsection{Query-dependent selection of entry points}
\label{sec:starters}

\begin{figure}[!t]
\centering
\includegraphics[width=\linewidth]{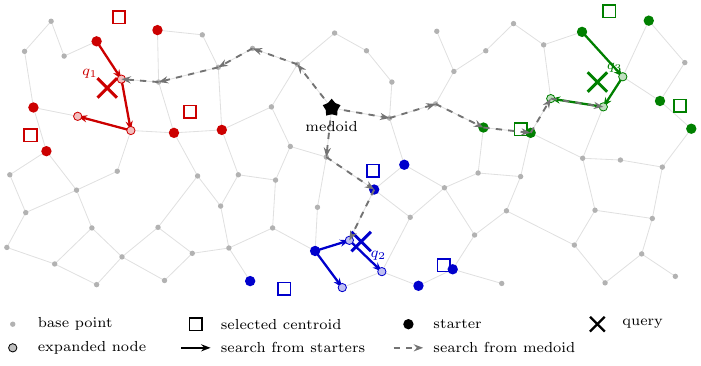}
\caption{Illustration of search from query-dependent starters.}
\label{STARTERS}
\end{figure}

DiskANN normally starts graph search from a medoid (or the closest of several medoids).
We instead choose base points near each query as entry points (starters).
Starting in a promising region avoids the need to traverse there from a potentially distant medoid and can reduce the number of nodes read from disk (Fig.~\ref{STARTERS}).

The method is summarized in Algorithm~\ref{alg:starters-search}.
At training time, we create \texttt{Cn} centroids from the supplied training data,
and each centroid receives up to \texttt{Cr} starters, by default \texttt{R} (the graph out-degree bound).
The assignment is described in Algorithm~\ref{alg:starters-assign}.
At search time, batched search performs a brute-force $k$-nearest neighbor ($k$-NN) search using squared $L_2$ distances
against the centroids and selects \texttt{Ck} of them (by default 3).
The centroids are stored separately from the disk index and loaded into memory on the device used for batch preparation.
The selected centroids contribute at most \texttt{Ck}~$\cdot$~\texttt{Cr} starter IDs before deduplication.
The IDs are ranked using the same approximate distance computation as during graph traversal,
and the bounded search queue keeps at most \texttt{L} of them.

\begin{algorithm}[!t]
\caption{Training and search with query-dependent starters}
\label{alg:starters-search}
\begin{algorithmic}[1]
\Require training vectors $T$; base vectors $X$ and graph $G$; query batch $Q$;
         parameters \texttt{Cn}, \texttt{Cr}, \texttt{Ck}, \texttt{L}
\Ensure graph search results for every $q \in Q$
\Statex \textit{Training (offline)}
\State $C \gets$ \texttt{Cn} centroids clustered from $T$
\State $S_c \gets$ \Call{AssignStarters}{$c$} for every $c \in C$ \Comment{Algorithm~\ref{alg:starters-assign}}
\Statex \textit{Search (per query batch)}
\State $N(q) \gets$ \texttt{Ck} nearest centroids of $q$, for all $q \in Q$ \Comment{batched, on GPU}
\ForAll{$q \in Q$}
  \State $S \gets \bigcup_{c \in N(q)} S_c$
  \State initialize the search queue of $q$ with at most \texttt{L} points of $S$ closest to $q$
  \State run graph search for $q$ from this queue
\EndFor
\end{algorithmic}
\end{algorithm}

The assignment algorithm (Algorithm~\ref{alg:starters-assign}) selects starters near each centroid
while penalizing overlap among their graph neighborhoods.
It splits base points into batches to handle large datasets.
The base data is split into contiguous batches, targeting at most 8\,GiB of input vectors per batch,
with at least \texttt{min\_assigned\_batches} batches (default 4).
At most \texttt{max\_assigned\_batches} batches are processed (default 20).
If the required batch count exceeds this cap, the remaining suffix of the base data is not considered.
For each centroid in each processed batch,
we retrieve \texttt{max\_cands} nearest points (default 512)
and retain an interim pool of \texttt{Cr}~$\cdot$~\texttt{interim\_cnt\_factor} points (factor defaults to 2):
roughly half are the closest candidates, and the rest are sampled at regular rank intervals from the remaining candidates.
The interim pools from all batches are then combined.
The seed is the closest of the first interim candidates from each processed batch.
Candidates are added greedily using a weighted score that combines
centroid distance with overlap with the selected starters' graph neighborhoods. Lower scores are preferred.
For a centroid $c$, let $P$ be its combined candidate pool and $S_c$ its current starter set.
Let $N^+(u)$ denote the outgoing neighbors of $u$, and let
$f_{S_c}(u)$ count the starters $s \in S_c$ for which $u \in \{s\} \cup N^+(s)$.
We normalize squared centroid distances over $P$ before selection:
\[
  \widetilde{d}_c(v) = \frac{\|v-c\|^2 - d_{\min}}{d_{\max} - d_{\min}},
  \qquad
  d_{\min} = \min_{u \in P}\|u-c\|^2,\quad
  d_{\max} = \max_{u \in P}\|u-c\|^2.
\]
The graph-overlap term and combined score are
\begin{equation}
\begin{aligned}
  g(v,S_c) &= \frac{f_{S_c}(v)}{|S_c|}
    + \frac{\sum_{u \in N^+(v)} f_{S_c}(u)}
           {\sum_{u \in N^+(v)} \max(1,f_{S_c}(u))}, \\
  \mathrm{score}(v) &= w_d\,\widetilde{d}_c(v) + w_g\,g(v,S_c).
\end{aligned}
\label{eq:starter-score}
\end{equation}
The first term of $g$ penalizes candidates in proportion to the fraction of selected starters covering them,
and the second measures overlap between the candidate's and the starters' neighborhoods.
The default weights are $w_d = w_g = 0.5$.

\begin{algorithm}[!t]
\caption{Graph-aware starters assignment}
\label{alg:starters-assign}
\begin{algorithmic}[1]
\Require base vectors $X$ and graph $G$; centroid $c$; parameter \texttt{Cr}
\Ensure starter set $S_c$ with $|S_c| \le \texttt{Cr}$
\State $P \gets$ candidate pool: points of $X$ nearest to $c$ and points sampled at larger ranks
\State $S_c \gets \{$the candidate in $P$ closest to $c\}$
\While{$|S_c| < \texttt{Cr}$ and some $v \in P \setminus S_c$ has $\mathrm{score}(v) < 1$}
  \State $S_c \gets S_c \cup \{\arg\min_{v \in P \setminus S_c} \mathrm{score}(v)\}$
\EndWhile
\Statex \textit{$\mathrm{score}(v)$ is defined in Equation~\ref{eq:starter-score}.}
\end{algorithmic}
\end{algorithm}

Appendix~\ref{app:starters} compares query-dependent starters with the medoid baseline,
focusing on disk reads at comparable recall.

\subsection{Changing block size and improving node locality on disk}
\label{sec:locality}

\begin{figure}[!t]
\centering
\includegraphics[width=\linewidth]{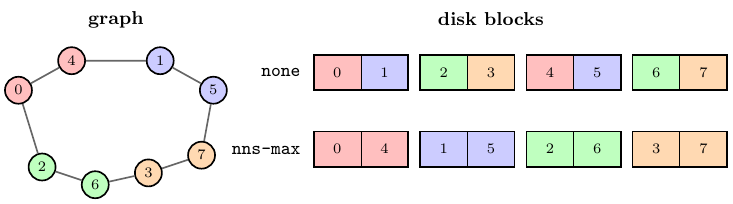}
\caption{Illustration of node locality in disk blocks.}
\label{BLOCK_LOCALITY}
\end{figure}

DiskANN uses 4\,KiB pages (blocks) by default. In the combined graph/vector layout used in these experiments,
each block stores node records containing a vector and its neighbors.
The number of nodes per block mainly depends on the vector size and graph out-degree.
For example, with \texttt{R} = 64, a block holds approximately 10 points from the \texttt{uint8\_t} bigann dataset,
but only 1 point from the \texttt{float32} 768D dataset.
Without block-point reuse, reading a block processes the requested node without retaining the other nodes for later use.
The goal is to reduce disk reads by reusing data from blocks that have already been read.
This requires a layout in which nodes that are close in the graph are stored in the same block.
Fig.~\ref{BLOCK_LOCALITY} illustrates this with two nodes per block: with the sequential layout (\texttt{none}),
graph neighbors such as 0 and 4 are stored in different blocks and require two reads,
whereas the \texttt{nns-max} layout described below places them in one block.

Increasing the logical block size allows more neighboring nodes to fit in the same block.  
An 8 or 16\,KiB read may therefore retrieve more points useful to the same query at a latency close to that of a 4\,KiB read.
A 4\,KiB logical block can be smaller than an SSD's internal NAND page (for example, 16\,KiB),
so a small host read may use only part of the data accessed internally.
Larger reads could make better use of that data if the additional points are useful to the search.
This is not a guarantee of better search performance: larger blocks also increase
bytes transferred and the cost of processing their contents.

\paragraph{Locality-aware block construction}
\label{sec:locality-nns-max}
\textbf{nns-max}: grow each block from a seed, maintaining a candidate set of unassigned outgoing
neighbors of nodes already in that block.
Each candidate $u$ has a graph score equal to the sum of:
\begin{enumerate}
  \item The number of outgoing neighbors of $u$ already in the block.
  \item The number of nodes in the block that list $u$ as an outgoing neighbor.
\end{enumerate}
At each selection, recompute the first component and use incrementally maintained counts for the second.
By default, choose the highest-scoring candidate, breaking ties by smaller point ID.
If no candidates remain, take another unassigned seed.
The algorithm is loosely based on the Starling paper.
Workers build blocks in parallel and compete for unassigned points, so the layout can vary across runs.

For bigann, we use geometric re-ranking of candidates (the optional $L_2$ re-ranking step).
First shortlist up to \texttt{K} candidates by graph score, then order
that shortlist by squared $L_2$ distance to the mean vector of the nodes currently in the block.
We use \texttt{K} = 50 for 4\,KiB blocks and 70 for 8\,KiB blocks.

\paragraph{Reusing blocks at search time}
\label{sec:locality-reuse}
DiskANN retrieves node records through block-aligned logical reads.
A logical read fetches one block, or multiple contiguous blocks when a node record does not fit in one.
In the combined graph/vector layout, reading one requested node also
loads the vectors and neighbor lists of the other nodes in its block.
There are two ways to reuse them.

\textit{Query-local cache of block points for later expansion.}
Other nodes from each fetched block are copied into a query-local cache, including their vector and neighbor lists.
If graph traversal later selects that node for expansion, its data can be read from the cache instead of issuing another disk read.
This mode preserves queue-driven traversal while reducing I/O.
Each worker's cache holds up to 3,000 nodes. Once full, it admits no new nodes and evicts none.
It is cleared between queries. Cached vectors also participate in final re-ranking.
This additional re-ranking can improve recall without extra disk reads, at the cost of more distance calculations.

\textit{Process block points immediately.}
Instead of retaining additional block points for possible later use,
search processes them as soon as their block is read,
even if ordinary traversal would not select them.
Each eligible, unexpanded point participates in final re-ranking using its on-disk vector.
If the point passes the distance filter described below,
search also expands its neighbor list:
newly discovered neighbors receive approximate distances from the in-memory compressed codes and compete
in the search queue.
This mode changes traversal rather than merely avoiding repeated reads.
It can discover useful regions of the graph earlier and reduce I/O, but it also evaluates more vectors and neighbor lists per block.
For a block containing $N$ points with maximum out-degree $R$, expanding its additional points can require
up to $(N - 1) \cdot R$ approximate distance calculations before accounting for already visited neighbors.
With many points per block, this work can become a bottleneck.

We apply a distance filter to co-located points to reject less promising expansions before computing
distances to their neighbors.
\texttt{bpm} (\texttt{block\_points\_distance\_\allowbreak threshold\_multiplier}) limits expansion
according to the current search queue.
For a positive multiplier \texttt{bpm}, once the queue contains \texttt{L}
entries, a block point is expanded only if
\[
  d_{\text{disk}} \le \texttt{bpm} \cdot d_{\text{tail}},
\]
where $d_{\text{disk}}$ is its squared $L_2$ query distance
computed from the on-disk vector and $d_{\text{tail}}$ is the largest approximate squared $L_2$ distance in the
current search queue.
The two distances come from different representations: $d_{\text{disk}}$ uses the original on-disk vector
(or its decoded, lightly compressed representation), whereas $d_{\text{tail}}$ uses the in-memory compressed
search codes.
A multiplier above 1 leaves room for approximation error,
reducing the risk of rejecting a useful point simply because these estimates disagree.
A typical experimental setting is $\texttt{bpm} = 1.25$.

\subsection{Asynchronous I/O implementation}
Our enhanced search uses Linux \texttt{io\_uring} for asynchronous disk reads.
In the synchronous baseline, a search worker submits a batch of reads and waits for the entire batch
before processing the retrieved nodes.
The asynchronous implementation processes completed reads while other requests remain outstanding.
Expanding the retrieved neighborhoods can discover new candidates whose reads are submitted without
waiting for the remaining requests from the earlier batch.
This allows disk access to overlap with traversal work within a query.

\section{Experimental setup}
\label{sec:experiments}

\subsection{Datasets}
The main experiments use four datasets: bigann (990M indexed vectors after reserving 10M for training, 128D, uint8),
sent\_enc (1B, 768D, float16), text2image (1B, 200D, float32), and qwen3\_4k (~140M, 4096D, float16).
Since we lack the storage space for 1B 4096-dimensional vectors,
we used approximately 140 million qwen3\_4k base vectors. Its storage size is comparable to 1B 768-dimensional sent\_enc.
Each main benchmark run uses 10,000 queries for bigann and 50,000 for each other dataset.
Full dataset descriptions, preprocessing and statistics are given in Appendix~\ref{sec:datasets}.

\subsection{Search hardware and storage}
\label{sec:hardware}

\paragraph{Search machine}
All search measurements were made on the same machine:
an AMD Ryzen Threadripper 1920X 12-Core Processor (12C/24T), 125.7\,GiB RAM and an NVIDIA GeForce RTX 3080 (12\,GiB).

\paragraph{Disk and filesystem}
The search index was on a Netac NVMe SSD 4\,TB (3.6\,TiB) with XFS.
To interleave 4 and 8\,KiB runs, we used separate XFS partitions with the corresponding block sizes,
formatting the 8\,KiB partition with \texttt{-b size=8192}. The system used Debian kernel package \texttt{6.12.105-1}, x86-64.
DiskANN opens the index with \texttt{O\_DIRECT} and also drops the index file's
OS page cache before each run.
Build hardware and preliminary filesystem experiments are described in Appendix~\ref{app:build-hardware}.

\subsection{Graph construction and search parameters}
\paragraph{Search parameters}
\label{sec:exp-params}
The main comparisons use one recall@10 target per dataset, shared by both graph builders and all search variants
(Table~\ref{tab:exp-params}).
The targets define operating points for comparing search variants within a dataset.
The main comparisons use the following search settings:
\begin{itemize}
  \item Beam width (\texttt{sw}, \texttt{-W}) = 2; 40 search workers (\texttt{-T 40}).
  \item DiskANN's shared DRAM cache of frequently visited graph nodes~\cite{Jayaram2019}
        is disabled for all configurations (\texttt{--num\_nodes\_to\_cache 0}).
        This cache is separate from the query-local block reuse described in Section~\ref{sec:locality-reuse}.
  \item Query batch size: 1 for the OPQ variants, 64 for the RQ variants. The RQ runs use GPU batch preparation.
  \item Starter centroids selected per query: \texttt{Ck} = 3 (\texttt{starters\_topk}) for the RQ variants.
  \item We vary \texttt{L} in steps of 10 to reach the target recall. Achieved recall need not be identical across configurations.
  \item For immediate expansion, \texttt{bpm} (Section~\ref{sec:locality-reuse})
        is 1.25 for sent\_enc.
        For bigann, it is 1.5 for Vamana and 1.35 for CAGRA.
        For text2image, both graph types use 1.25 with uncompressed 4\,KiB blocks and 1.1 otherwise.
        The filter is disabled for qwen3\_4k.
\end{itemize}

\paragraph{Training parameters}

Table~\ref{tab:exp-params} lists the dataset-specific parameters.
\emph{Starter centroids} is the number of centroids \texttt{Cn} used to select query-dependent starters
(Section~\ref{sec:starters}).
\emph{RQ code} gives the Faiss notation of the residual quantizer used by the enhanced variants:
\texttt{RQ}$M$\texttt{x}$b$ denotes $M$ codebooks with $b$-bit indices, so \texttt{RQ63x8} occupies 63 bytes,
plus one byte for the quantized norm.
\emph{Base OPQ code} is the code size of optimized product quantization (OPQ), the product quantizer with
a learned rotation that compresses the in-memory search vectors in \texttt{base}.

\begin{table}[!t]
\centering
\caption{Dataset-specific search parameters.}
\label{tab:exp-params}
\renewcommand{\arraystretch}{1.2}
\begin{tabular}{lllll}
\textbf{Dataset} & \begin{tabular}[t]{@{}l@{}}\textbf{Target}\\\textbf{recall@10}\end{tabular} & \begin{tabular}[t]{@{}l@{}}\textbf{Starter}\\\textbf{centroids}\end{tabular} & \textbf{RQ code} & \begin{tabular}[t]{@{}l@{}}\textbf{Base OPQ}\\\textbf{code}\end{tabular} \\
\hline
sent\_enc              & 90\% & 100100 & \texttt{RQ63x8}, 64 bytes & 64 bytes \\
qwen3\_4k              & 95\% & 35000  & \texttt{RQ63x8}, 64 bytes & 64 bytes \\
text2image (t2i)       & 90\% & 100100 & \texttt{RQ63x8}, 64 bytes & 64 bytes \\
bigann                 & 99\% & 100100 & \texttt{RQ23x8}, 24 bytes & 24 bytes \\
\hline
\end{tabular}
\end{table}

OPQ and RQ are trained on 500100 vectors.
Starter centroids use spherical k-means for sent\_enc and ordinary k-means otherwise.
Starter assignment uses \texttt{max\_assigned\_batches} = 200.

\paragraph{Graph construction parameters}
Final graph out-degree is bounded by \texttt{R} = 64 for both indexes.
Vamana uses build list size \texttt{LB} = 600,
pruning parameter $\alpha = 1.2$ and \texttt{graph\_max\_candidates\_size 750}.
Vamana uses k-means partitions, except for bigann, which is built monolithically.
CAGRA uses balanced k-means partitioning and IVF-PQ
(\texttt{cagra\_build\_type ivfpq} for $k$-NN graph building, intermediate graph out-degree 80, \texttt{pq\_bits} 8),
with the dataset-specific settings given in Table~\ref{tab:exp-cagra}.
For both partitioned builds, each point is assigned to two partitions; their graphs are built
independently with out-degree bound $\lfloor 2R/3 \rfloor = 42$ and then merged into a single graph.

\begin{table}[!t]
\centering
\caption{Dataset-specific graph construction parameters.}
\label{tab:exp-cagra}
\renewcommand{\arraystretch}{1.2}
\begin{tabular}{lllll}
 & \multicolumn{3}{c}{\textbf{CAGRA}} & \textbf{Vamana} \\
\textbf{Dataset} & \textbf{\texttt{pq\_dim}} & \textbf{\texttt{nprobes}} & \textbf{Partitions} & \textbf{Partitions} \\
\hline
sent\_enc  & 192 & 100 & 20 & 9 \\
qwen3\_4k  & 256 & 48  & 18 & 5 \\
text2image & 100 & 100 & 20 & 6 \\
bigann     & 128 & 100 & 20 & 1 \\
\hline
\end{tabular}
\end{table}

\paragraph{Search parameter selection}
Parameters were selected empirically by grid search.
We tried several \texttt{bpm} values in preliminary runs and fixed the settings listed above before the main campaigns.
We use \texttt{T=40} and \texttt{sw=2} for both \texttt{base} and the enhanced methods.
These parameters were selected for the synchronous \texttt{base} method:
40 workers keep the SSD busy while a narrow beam width limits each worker's blocking read batch.
We retain the selected worker count and beam width rather than tune each method separately (see Section~\ref{sec:aio-worker-count}).

\subsection{Experiment variants}
\label{sec:exp-variants}
Table~\ref{tab:exp-variants} summarizes the method families.
The \texttt{base} configuration uses 4\,KiB blocks and uncompressed on-disk vectors.

\begin{table}[!t]
\centering
\caption{Experiment method families.}
\label{tab:exp-variants}
\renewcommand{\arraystretch}{1.2}
\resizebox{\textwidth}{!}{\begin{tabular}{lllll}
\textbf{Method} & \textbf{In-memory codes} & \textbf{Entry points} & \textbf{Block layout / reuse} & \textbf{I/O mode} \\
\hline
\texttt{base}        & OPQ & Medoids         & Original / none                       & Synchronous \\
\texttt{rqstarters}  & RQ  & Query-dependent & Original / none                       & Asynchronous \\
\texttt{full}        & RQ  & Query-dependent & Locality-aware / query-local cache    & Asynchronous \\
\texttt{pqblockdist} & OPQ & Medoids         & Locality-aware / immediate expansion  & Asynchronous \\
\texttt{rqblockdist} & RQ  & Query-dependent & Locality-aware / immediate expansion  & Asynchronous \\
\hline
\end{tabular}}
\end{table}

Block size and on-disk codec are specified by the suffixes.

\paragraph{Block-size suffixes}
\texttt{*4k} and \texttt{*8k} denote 4 and 8\,KiB logical blocks, respectively.
For example, \texttt{full} and \texttt{full4k} both denote 4\,KiB variants.
Filesystem details are given in Section~\ref{sec:hardware}.

\paragraph{On-disk vector codecs}
DiskANN already supports on-disk PQ to reduce the SSD footprint.
Our implementation supports selected Faiss codecs (SQ, EDEN, RaBitQ) for on-disk vectors.
It is used as a complement to block reuse.
The suffixes \texttt{\_disksqfp16} and \texttt{\_diskeden7} denote variants that lightly compress the original
vectors stored on disk.
These vectors are used for re-ranking and for the distance filter during immediate expansion.
Compression can slightly worsen re-ranking quality, so a larger \texttt{L} may be needed to recover
the target recall.
The codec and its effect on block packing depend on the dataset.
We use Faiss implementations with these factory strings:
\begin{itemize}
  \item sent\_enc (\texttt{*\_diskeden7}): Eden with \texttt{RR,EDEN7BIASED}. It doubles the number of points
        per block in these runs. \texttt{7} is the number of bits per component. \texttt{RR} is a random
        rotation transform. The \texttt{BIASED} variant was selected because it performed better empirically.
  \item qwen3\_4k (\texttt{*\_diskeden7}): Eden with \texttt{HR,EDEN7}, where \texttt{HR} is a randomized
        Hadamard rotation. A point fits in one 4\,KiB block instead of three; two fit in an 8\,KiB block.
        We therefore test block reuse with 8\,KiB blocks on this dataset.
  \item text2image (\texttt{*\_disksqfp16}): half-precision scalar quantization with \texttt{SQfp16},
        combined with immediate expansion.
\end{itemize}

\subsection{Measurement methodology}
\label{sec:exp-methodology}
We call a group of configurations tested together a benchmark campaign.
Within each execution, we interleaved runs across configurations rather than completing all runs of one configuration first.
For each dataset and graph builder, we executed the campaign comparing \texttt{base} with the selected configuration on three separate occasions.

For bigann and qwen3\_4k, a single campaign per graph builder included all main configurations, including both block sizes.
For sent\_enc and text2image, the full set of indexes for each graph did not fit on the SSD at once.
We therefore evaluated the components in three campaigns for sent\_enc and two for text2image.
We then held the chosen search parameters fixed and ran additional campaigns interleaving \texttt{base} with compressed immediate expansion:
4\,KiB for sent\_enc and both 4 and 8\,KiB for text2image.
Tables~\ref{tab:exp-best-vamana} and~\ref{tab:exp-best-cagra} use only runs in which the baseline and selected configuration were directly interleaved.

We pool successful runs of each configuration across executions of the same campaign, weighting each run equally.
Section~\ref{sec:benchmark-stability} reports execution means and run counts.

Build steps and their outputs are cached and reused whenever their inputs and parameters match.
Thus, when comparing search methods for a given dataset and graph configuration, the same graph is used.
Trained codecs, starter centroids and assignments, and other compatible artifacts are reused as well.

\subsection{Metrics}
\label{sec:exp-metrics}
For each configuration, we report recall@10, throughput, and diagnostics for search and I/O:
\begin{itemize}
    \item \emph{Mean QPS} is the arithmetic mean of per-run QPS.
          For each run, QPS is the number of queries divided by the wall-clock time of the entire search pipeline,
          including GPU batch precomputation,
          starter-centroid selection, CPU/\allowbreak GPU data transfers and worker queueing.
          One-time setup before the timed search is excluded.
        \emph{QPS stddev} is the sample standard deviation of per-run QPS, measuring run-to-run variability.
    \item \emph{Mean query processing time (mean QPT)} is the mean elapsed time from the start to the end of a worker's search for one query,
          including I/O waits, but excludes batch preparation.
          Batch preparation time is reported in (Table~\ref{tab:exp-rqstarters}).
  \item \emph{Logical reads/q} is the number of read operations requested by the DiskANN algorithm per query.
        Each logical read retrieves one or more blocks.
        \emph{Logical KiB/q} is the total number of bytes requested by DiskANN per query, divided by 1024.
  \item \emph{Cache hits/q} counts queue selections served from retained block data per query (full family),
        plus selections skipped because immediate expansion has already expanded their neighborhoods.
  \item \emph{Approximate distance computations} count evaluations using the in-memory search codes.
        \emph{CPU time per query} is process CPU time summed across threads and divided by the query count.
  \item \emph{I/O wait} is worker wall time spent waiting for graph-read completions per query.
\end{itemize}

\section{Results}
\label{sec:results}

To verify that the speedups hold across graph-building methods, we evaluate them on Vamana- and CAGRA-built graphs,
selected from the variants compared in Appendix~\ref{app:graphs}.
We start with the traversal-guidance configuration, then examine variants that add block reuse or change how nodes are packed on disk.
We report the throughput of the combined configurations and follow up with comparisons of I/O mode and search concurrency.
The metrics are defined in Section~\ref{sec:exp-metrics}.

\subsection{Residual quantization and query-dependent entry points}
\label{sec:results-guidance}
The \texttt{rqstarters} configuration uses RQ codes, query-dependent entry points, batched preparation, and asynchronous I/O, while retaining the original disk layout.
Table~\ref{tab:exp-rqstarters} compares this configuration with \texttt{base}, which uses OPQ, medoids, and synchronous I/O.
Section~\ref{sec:results-async} compares I/O modes separately for selected configurations.
Relative to \texttt{base}, \texttt{rqstarters} reduces logical reads/query by approximately 15--44\% and improves mean throughput
by $1.24$--$1.87\times$ across the eight dataset/graph combinations.
The largest read reductions occur on text2image.
Its CAGRA \texttt{rqstarters} run reaches 91.088\% recall, exceeding the 90\% target by more than one percentage point.

\begin{table}[!htbp]
\centering
\caption{Traversal guidance versus the interleaved baseline. Except for \texttt{base} QPS and speedup, metrics refer to \texttt{rqstarters}.
 On Vamana text2image only executions 2 and 3 are used.}
\label{tab:exp-rqstarters}
\renewcommand{\arraystretch}{1.2}
\resizebox{\textwidth}{!}{\begin{tabular}{llrrrrrrr}
\textbf{Dataset} & \textbf{Graph} & \textbf{L} & \shortstack{\textbf{Recall@10}\\\textbf{(\%)}} & \shortstack{\texttt{base}\\\textbf{QPS}} & \shortstack{\texttt{rqstarters}\\\textbf{QPS}} & \textbf{Speedup} & \shortstack{\textbf{Logical}\\\textbf{reads/q}} & \shortstack{\textbf{Prep. / search}\\\textbf{(ms/q)}} \\
\hline
sent\_enc  & Vamana & 540 & 90.091 & 303.2 & $376.7 \pm 12.6$   & $1.24\times$ & 545.4 & 0.085 / 106.2 \\
sent\_enc  & CAGRA  & 500 & 90.155 & 311.8 & $393.3 \pm 21.3$   & $1.26\times$ & 506.5 & 0.084 / 101.9 \\
qwen3\_4k  & Vamana & 210 & 95.030 & 558.1 & $739.6 \pm 49.4$   & $1.33\times$ & 214.0 & 0.125 / 54.3 \\
qwen3\_4k  & CAGRA  & 130 & 95.067 & 712.4 & $1107.3 \pm 101.9$ & $1.55\times$ & 135.1 & 0.125 / 36.4 \\
text2image & Vamana & 590 & 90.139 & 176.9 & $330.5 \pm 20.3$   & $1.87\times$ & 597.2 & 0.050 / 121.4 \\
text2image & CAGRA  & 650 & 91.088 & 163.7 & $297.5 \pm 17.2$   & $1.82\times$ & 657.3 & 0.049 / 134.8 \\
bigann     & Vamana & 440 & 99.014 & 286.2 & $407.0 \pm 46.4$   & $1.42\times$ & 441.5 & 0.027 / 99.2 \\
bigann     & CAGRA  & 460 & 99.012 & 265.7 & $378.5 \pm 41.0$   & $1.42\times$ & 463.0 & 0.027 / 106.6 \\
\hline
\end{tabular}}
\end{table}

For \texttt{rqstarters}, preparing a batch of 64 queries takes approximately 1.7--8.0\,ms,
including lookup-table preparation, starter-centroid selection, transfers and synchronization.
Dividing by 64 gives the amortized preparation time of 27--125\,$\mu$s/query reported in the final column
alongside the mean query processing time of 36--135\,ms.
Preparation overlaps with CPU traversal and is included in QPS.
Even at the highest throughput in Table~\ref{tab:exp-rqstarters} (1107.3 QPS on qwen3\_4k, CAGRA),
the pipeline completes 64 queries every 58\,ms on average, while preparing the next 64 takes about 8.0\,ms.
Preparation therefore keeps pace with search at the tested batch size.

\subsection{Locality-aware block access}
\label{sec:results-locality}

\paragraph{Query-local caching versus immediate expansion}
For brevity, we show the detailed block-reuse and packing comparisons on CAGRA-built graphs.
Table~\ref{tab:exp-block-reuse} holds block size and on-disk representation fixed within each dataset group.
Immediate expansion achieves the highest mean QPS in each group, although its advantage over caching is small on qwen3\_4k.
Compared with caching, it reduces reads/query and I/O-wait time while increasing approximate
distance computations and CPU time/query.

The largest gain over caching occurs on bigann, consistent with its denser block packing.
With these configurations, blocks hold 2 points for sent\_enc, 3 for text2image, 10 for bigann and 2 for qwen3\_4k.
More points per block offer more reuse opportunities and yield larger QPS gains in these results.
However, bigann is also the only dataset for which we used $L_2$ re-ranking during block construction
(Section~\ref{sec:locality-nns-max}), because cache reuse was weak without it.
We did not test $L_2$ re-ranking on the other datasets.
A larger \texttt{L} also generally makes search visit more blocks, increasing opportunities
to cache or immediately expand co-located nodes.

\begin{table}[!t]
\centering
\caption{Block-reuse comparisons on CAGRA-built graphs. sent\_enc, text2image and bigann use 4\,KiB blocks and
 uncompressed on-disk vectors; qwen3\_4k uses 8\,KiB blocks and Eden7. We include \texttt{rqstarters} only where it was interleaved with both reuse modes.}
\label{tab:exp-block-reuse}
\renewcommand{\arraystretch}{1.2}
\resizebox{\textwidth}{!}{\begin{tabular}{lllllllll}
\textbf{Dataset} & \textbf{Experiment} & \textbf{L} & \textbf{QPS} & \shortstack[l]{\textbf{Logical}\\\textbf{reads/q}} & \shortstack[l]{\textbf{Approx.}\\\textbf{distances/q}} & \textbf{CPU (ms/q)} & \shortstack[l]{\textbf{I/O wait}\\\textbf{(ms/q)}} & \textbf{Est. delay ($\mu$s)} \\
\hline
sent\_enc & \texttt{full4k}                  & 500 & $411.7 \pm 22.3$  & 484.8 & 32085 & 18.87 & 81.71 & 14.3 \\
sent\_enc & \texttt{rqblockdist4k}           & 440 & $462.7 \pm 25.9$  & 427.9 & 38593 & 21.68 & 67.62 & 19.3 \\
\hline
text2image & \texttt{rqstarters}             & 650 & $297.5 \pm 17.2$  & 657.3 & 38839 & 21.00 & 118.17 & 12.5 \\
text2image & \texttt{full}                   & 520 & $409.7 \pm 19.3$  & 476.9 & 31191 & 18.35 & 82.57 & 16.6 \\
text2image & \texttt{rqblockdist}            & 450 & $464.0 \pm 27.5$  & 417.5 & 53287 & 28.67 & 59.01 & 33.2 \\
\hline
bigann    & \texttt{rqstarters}              & 460 & $378.5 \pm 41.0$   & 463.0 & 27281 & 13.15 & 96.53 & 11.5 \\
bigann    & \texttt{full}                    & 440 & $482.5 \pm 56.2$   & 354.2 & 26122 & 13.23 & 72.85 & 13.2 \\
bigann    & \texttt{rqblockdist}             & 310 & $660.0 \pm 76.9$   & 256.8 & 48594 & 17.40 & 44.74 & 32.4 \\
\hline
qwen3\_4k & \texttt{full8k\_diskeden7}        & 130 & $1309.8 \pm 131.0$ & 125.4 & 8653  & 6.87 & 24.85 & 18.0 \\
qwen3\_4k & \texttt{rqblockdist8k\_diskeden7} & 130 & $1324.1 \pm 144.0$ & 125.2 & 13681 & 8.79 & 22.34 & 28.7 \\
\hline
\end{tabular}}
\end{table}

Higher CPU time/query does not imply a throughput penalty:
with asynchronous I/O,
approximate distance computations can overlap outstanding reads.
For example, on CAGRA bigann,
immediate expansion increases CPU time/query from 13.23 to 17.40\,ms,
but reduces worker I/O-wait time/query from 72.9 to 44.7\,ms and raises mean QPS from 482.5 to 660.0.
The table also reports estimated completion delay (\texttt{est\_completion\_delay\_us}),
defined as $\max(0,\text{mean graph-request time} - \text{device read await})$.
Graph-request time runs from submission until the worker reaps completion.
Device read await is the mean block-device read completion latency, including queueing
(\texttt{r\_await} in \texttt{iostat}), measured across all reads on the monitored device.
The estimate reflects additional request time, including delays in reaping completions
while workers perform other tasks.

For CAGRA qwen3\_4k with compressed 8\,KiB blocks,
immediate expansion and caching require nearly identical reads/query (125.2 versus 125.4).
The 1.1\% difference in mean throughput (1324.1 versus 1309.8 QPS) is small relative to run-to-run variation.
The target recall is already reached with a relatively small \texttt{L},
suggesting limited headroom for immediate expansion to shorten traversal further.
With only two points per block, opportunities for additional reuse are also limited.

Block size and on-disk compression determine how much reuse is possible, as examined next.

\paragraph{Block packing for reuse}
\label{sec:results-packing}

Table~\ref{tab:exp-block-packing} compares search throughput and disk reads per query across configurations with different block sizes and on-disk vector representations.

The final column reports mean worker time per query for approximate distance computation, I/O wait,
on-disk vector distance computation, and other work. Query-local preparation is omitted.

On text2image, float32-to-float16 scalar quantization lets immediate expansion reuse more records per read
without shrinking individual reads at a fixed block size.
The codec has little impact on search quality and adds little distance-computation overhead.

On qwen3\_4k, Eden7 lets two records fit in an 8\,KiB block in the locality-aware variants.
It also has a distinct effect even without reuse: in the 4\,KiB \texttt{rqstarters} comparison,
each logical read fetches 4\,KiB instead of 12\,KiB because the compressed record fits in one block.
That comparison measures the read-size effect on \texttt{rqstarters}, not the effect of compression on \texttt{base}.

\begin{table}[!t]
\centering
\caption{Block size and compression on CAGRA-built graphs. For sent\_enc and text2image, the 4 and 8\,KiB rows come from separate component campaigns. For bigann and qwen3\_4k, both sizes were interleaved.}
\label{tab:exp-block-packing}
\renewcommand{\arraystretch}{1.2}
\resizebox{\textwidth}{!}{\begin{tabular}{llllllll}
\textbf{Dataset} & \textbf{Experiment} & \textbf{L} & \textbf{QPS} & \shortstack[l]{\textbf{Logical}\\\textbf{reads/q}} & \shortstack[l]{\textbf{Logical}\\\textbf{KiB/q}} & \shortstack[l]{\textbf{Cache}\\\textbf{hits/q}} & \shortstack[l]{\textbf{Mean worker time (ms/query)}\\\textbf{dist./IO/full/other}} \\
\hline
sent\_enc  & \texttt{rqblockdist4k}            & 440 & $462.7 \pm 25.9$   & 427.9 & 1711.7 & 15.0 & 9.05 / 67.62 / 0.05 / 9.88 \\
sent\_enc  & \texttt{rqblockdist4k\_diskeden7}  & 430 & $494.7 \pm 20.5$   & 390.0 & 1560.2 & 36.4 & 12.49 / 52.04 / 3.30 / 12.81 \\
sent\_enc  & \texttt{rqblockdist8k}            & 390 & $482.9 \pm 45.5$   & 354.8 & 2838.5 & 32.8 & 12.73 / 58.94 / 0.11 / 11.72 \\
sent\_enc  & \texttt{rqblockdist8k\_diskeden7}  & 380 & $480.1 \pm 42.9$   & 327.5 & 2620.3 & 48.1 & 17.09 / 45.07 / 5.90 / 15.55 \\
\hline
text2image & \texttt{rqblockdist}              & 450 & $464.0 \pm 27.5$   & 417.5 & 1670.0 & 38.2 & 13.90 / 59.01 / 0.03 / 13.45 \\
text2image & \texttt{rqblockdist\_disksqfp16}   & 410 & $543.0 \pm 38.1$   & 352.3 & 1409.1 & 62.2 & 10.89 / 51.10 / 0.18 / 11.78 \\
text2image & \texttt{rqblockdist8k}            & 390 & $515.6 \pm 50.0$   & 329.9 & 2639.0 & 64.4 & 11.68 / 55.08 / 0.05 / 11.44 \\
text2image & \texttt{rqblockdist8k\_disksqfp16} & 360 & $570.0 \pm 53.2$   & 287.1 & 2296.5 & 76.7 & 13.36 / 42.57 / 0.36 / 14.41 \\
\hline
bigann     & \texttt{rqblockdist}              & 310 & $660.0 \pm 76.9$   & 256.8 & 1027.1 & 55.7 & 6.10 / 44.74 / 0.02 / 10.20 \\
bigann     & \texttt{rqblockdist8k}            & 280 & $706.9 \pm 71.7$   & 218.4 & 1747.1 & 63.9 & 7.61 / 36.79 / 0.05 / 12.35 \\
\hline
qwen3\_4k  & \texttt{rqstarters}               & 130 & $1107.3 \pm 101.9$ & 135.1 & 1621.5 & 0.0 & 1.33 / 33.28 / 0.16 / 1.60 \\
qwen3\_4k  & \texttt{rqstarters\_diskeden7}     & 140 & $1284.9 \pm 126.8$ & 145.0 & 580.0  & 0.0 & 1.54 / 26.75 / 1.42 / 1.61 \\
qwen3\_4k  & \texttt{full8k\_diskeden7}         & 130 & $1309.8 \pm 131.0$ & 125.4 & 1003.1 & 9.0 & 1.53 / 24.85 / 2.39 / 1.96 \\
qwen3\_4k  & \texttt{rqblockdist8k\_diskeden7}  & 130 & $1324.1 \pm 144.0$ & 125.2 & 1001.2 & 8.7 & 2.56 / 22.34 / 2.82 / 2.70 \\
\hline
\end{tabular}}
\end{table}

On sent\_enc, denser packing does not guarantee a throughput gain.
The clearest example is 8\,KiB immediate expansion: Eden7 reduces reads/query and I/O-wait time
(from 58.9 to 45.1\,ms/query), but mean QPS remains almost unchanged (482.9 versus 480.1).
On-disk vector distance computation increases from 0.11 to 5.90\,ms/query,
while approximate distance computation and other work together take an additional 8.2\,ms/query.
Estimated completion delay grows from 33.7 to 96.2\,$\mu$s.
Thus, the reduction in I/O wait is offset by additional computation, consistent with overhead from
evaluating compressed on-disk vectors and processing more block points.

Increasing block size from 4 to 8\,KiB gives \texttt{rqblockdist} more co-located points to expand from each fetched block.
These additional expansions allow the target recall to be reached at a lower tested \texttt{L}
on sent\_enc, text2image and bigann.
Reads/query decrease as more traversal work is served by each block and a smaller search queue is enough for the target recall.
On CAGRA bigann, 8\,KiB immediate expansion improves mean throughput by 7.1\% over 4\,KiB (706.9 versus 660.0 QPS) despite transferring more bytes per query.
On Vamana bigann, the ordering reverses: 4\,KiB reaches 501.0 QPS versus 473.2 for 8\,KiB.
On CAGRA qwen3\_4k, compressed 8\,KiB block reuse reaches 1309.8--1324.1 QPS, only slightly above the 1284.9 QPS of compressed 4\,KiB \texttt{rqstarters} without reuse.

\subsection{OPQ versus RQ with immediate block expansion}
\label{sec:results-block-guidance}
To test whether traversal guidance still helps when both methods immediately expand co-located nodes,
we ran one supplementary interleaved campaign per dataset on CAGRA-built graphs.
Within each pair, we fixed the block size, on-disk representation, distance filter and asynchronous I/O mode.
We tuned \texttt{L} separately.

\begin{table}[!htbp]
\centering
\caption{Immediate expansion on CAGRA-built graphs. Paired values show \texttt{pqblockdist} $\to$ \texttt{rqblockdist}.
 Runs are per configuration. Speedup and the reduction in logical reads/query are relative to \texttt{pqblockdist} in the same campaign.}
\label{tab:exp-block-guidance}
\renewcommand{\arraystretch}{1.2}
\resizebox{\textwidth}{!}{\begin{tabular}{llrrrrrr}
\textbf{Dataset} & \shortstack[l]{\textbf{Block size /}\\\textbf{disk vectors}} & \textbf{Runs} & \textbf{L} & \textbf{Recall@10 (\%)} & \textbf{Mean QPS} & \textbf{Speedup} & \shortstack{\textbf{Reads/q}\\\textbf{reduction}} \\
\hline
sent\_enc  & 4\,KiB / Eden7 & 13 & $490 \to 430$ & $90.001 \to 90.148$ & $434.7 \to 484.4$  & $1.11\times$ & 13.2\% \\
sent\_enc  & 8\,KiB / Eden7 & 13 & $440 \to 380$ & $90.066 \to 90.008$ & $449.9 \to 488.9$  & $1.09\times$ & 14.0\% \\
qwen3\_4k  & 8\,KiB / Eden7 & 23 & $140 \to 130$ & $95.008 \to 95.237$ & $793.1 \to 1471.5$ & $1.86\times$ & 12.7\% \\
text2image & 4\,KiB / SQfp16 & 13 & $750 \to 410$ & $90.010 \to 90.146$ & $277.0 \to 519.2$ & $1.87\times$ & 46.0\% \\
text2image & 8\,KiB / SQfp16 & 13 & $640 \to 360$ & $90.055 \to 90.167$ & $321.8 \to 551.0$ & $1.71\times$ & 44.3\% \\
bigann & 4\,KiB / uncompressed & 35 & $420 \to 310$ & $99.008 \to 99.012$ & $559.3 \to 746.4$ & $1.33\times$ & 26.0\% \\
bigann & 8\,KiB / uncompressed & 35 & $370 \to 280$ & $99.016 \to 99.015$ & $610.1 \to 783.0$ & $1.28\times$ & 24.0\% \\
\hline
\end{tabular}}
\end{table}

The RQ configuration achieved higher mean throughput in all seven comparisons.
On text2image, it reduced logical reads by 44--46\%.
On qwen3\_4k, the 85.5\% throughput gain accompanied only a 12.7\% reduction in reads.
Query preparation also differed substantially: OPQ took 15.77\,ms/query inside the worker, compared with 0.091\,ms for RQ plus an amortized 0.128\,ms/query for GPU batch preparation outside the worker.

\subsection{Combined performance across datasets and graph builders}
\label{sec:results-combined}

For each dataset and graph builder, Tables~\ref{tab:exp-best-vamana} and~\ref{tab:exp-best-cagra} compare
\texttt{base} with the selected enhanced configuration at 40 workers and beam width 2.
The resulting speedups range from $1.45$ to $3.11\times$ for Vamana and from $1.56$ to $3.63\times$ for CAGRA.
The largest gains occur on text2image, where compressed 8\,KiB immediate expansion reduces logical
reads/query by approximately 70\% for Vamana and 75\% for CAGRA relative to their respective baselines.

All eight selected configurations use immediate expansion (\texttt{rqblockdist}), although caching performs similarly on CAGRA qwen3\_4k (Table~\ref{tab:exp-block-reuse}).

These techniques generally work better on CAGRA-built graphs,
yielding larger throughput gains over their respective baselines on every dataset.
For all reported \texttt{rqblockdist} variants with the same block size and on-disk codec across graph builders,
CAGRA-built indices reach the target recall with a lower search queue capacity \texttt{L} than Vamana-built indices.
This advantage is not uniform for \texttt{base}: CAGRA requires a lower tested \texttt{L} on sent\_enc and qwen3\_4k,
but a higher one on bigann and text2image.

\begin{table}[!htbp]
\centering
\caption{Interleaved baseline and selected configurations on Vamana-built graphs, at 40 workers and beam width 2.}
\label{tab:exp-best-vamana}
\renewcommand{\arraystretch}{1.2}
\small
\setlength{\tabcolsep}{2pt}
\begin{tabular}{@{}llrrrrrrrrr@{}}
\textbf{Dataset} & \textbf{Experiment} & \textbf{L} & \rotatebox{90}{\textbf{Recall@10 (\%)}} & \rotatebox{90}{\textbf{Mean QPS}} & \rotatebox{90}{\textbf{QPS stddev}} & \rotatebox{90}{\textbf{Speed-up}} & \rotatebox{90}{\textbf{Logical reads/q}} & \rotatebox{90}{\textbf{Logical KiB/q}} & \rotatebox{90}{\textbf{Cache hits/q}} & \rotatebox{90}{\textbf{Mean QPT (ms)}} \\
\hline
sent\_enc  & \texttt{base}                       & 630  & 90.024 & 296.490 & 24.141 & 1.00x & 649.897  & 2599.588 & 0.000  & 135.572 \\
sent\_enc  & \begin{tabular}[t]{@{}l@{}}\texttt{rqblockdist4k}\\\texttt{\_diskeden7}\end{tabular}   & 480  & 90.069 & 429.866 & 28.303 & 1.45x & 450.406 & 1801.625 & 34.266 & 93.331 \\
\hline
qwen3\_4k  & \texttt{base}                       & 240  & 95.017 & 558.066 & 34.822 & 1.00x & 252.060  & 3024.718 & 0.000  & 71.916 \\
qwen3\_4k  & \begin{tabular}[t]{@{}l@{}}\texttt{rqblockdist8k}\\\texttt{\_diskeden7}\end{tabular}   & 210  & 95.047 & 869.494 & 82.159 & 1.56x & 202.314 & 1618.513 & 11.320 & 46.421 \\
\hline
text2image & \texttt{base}                       & 1040 & 90.034 & 166.720 & 13.552 & 1.00x & 1074.153 & 4296.613 & 0.000  & 241.346 \\
text2image & \begin{tabular}[t]{@{}l@{}}\texttt{rqblockdist8k}\\\texttt{\_disksqfp16}\end{tabular}  & 390  & 90.081 & 517.814 & 38.353 & 3.11x & 323.369 & 2586.950 & 70.945 & 77.574 \\
\hline
bigann     & \texttt{base}                       & 610  & 99.006 & 286.173 & 28.637 & 1.00x & 623.148  & 2492.592 & 0.000  & 140.987 \\
bigann     & \texttt{rqblockdist}                & 380  & 99.022 & 500.971 & 52.165 & 1.75x & 358.167  & 1432.670 & 23.317 & 80.386 \\
\hline
\end{tabular}
\end{table}

\begin{table}[!htbp]
\centering
\caption{Interleaved baseline and selected configurations on CAGRA-built graphs, at 40 workers and beam width 2.}
\label{tab:exp-best-cagra}
\renewcommand{\arraystretch}{1.2}
\small
\setlength{\tabcolsep}{2pt}
\begin{tabular}{@{}llrrrrrrrrr@{}}
\textbf{Dataset} & \textbf{Experiment} & \textbf{L} & \rotatebox{90}{\textbf{Recall@10 (\%)}} & \rotatebox{90}{\textbf{Mean QPS}} & \rotatebox{90}{\textbf{QPS stddev}} & \rotatebox{90}{\textbf{Speed-up}} & \rotatebox{90}{\textbf{Logical reads/q}} & \rotatebox{90}{\textbf{Logical KiB/q}} & \rotatebox{90}{\textbf{Cache hits/q}} & \rotatebox{90}{\textbf{Mean QPT (ms)}} \\
\hline
sent\_enc  & \texttt{base}                       & 590  & 90.126 & 319.705  & 23.455  & 1.00x & 609.279  & 2437.115 & 0.000  & 125.612 \\
sent\_enc  & \begin{tabular}[t]{@{}l@{}}\texttt{rqblockdist4k}\\\texttt{\_diskeden7}\end{tabular}   & 430  & 90.147 & 499.126 & 21.364 & 1.56x & 390.044 & 1560.175 & 36.365 & 80.190 \\
\hline
qwen3\_4k  & \texttt{base}                       & 150  & 95.107 & 712.438  & 51.945  & 1.00x & 163.997  & 1967.961 & 0.000  & 56.418 \\
qwen3\_4k  & \begin{tabular}[t]{@{}l@{}}\texttt{rqblockdist8k}\\\texttt{\_diskeden7}\end{tabular}   & 130  & 95.236 & 1324.071 & 144.011 & 1.86x & 125.153 & 1001.221 & 8.733 & 30.516 \\
\hline
text2image & \texttt{base}                       & 1110 & 90.009 & 158.366  & 15.564  & 1.00x & 1146.314 & 4585.256 & 0.000  & 254.785 \\
text2image & \begin{tabular}[t]{@{}l@{}}\texttt{rqblockdist8k}\\\texttt{\_disksqfp16}\end{tabular}  & 360  & 90.167 & 575.543 & 68.776 & 3.63x & 287.043 & 2296.344 & 76.729 & 70.720 \\
\hline
bigann     & \texttt{base}                       & 640  & 99.011 & 265.693  & 28.507  & 1.00x & 651.872  & 2607.489 & 0.000  & 151.896 \\
bigann     & \texttt{rqblockdist8k}              & 280  & 99.015 & 706.935  & 71.735  & 2.66x & 218.386  & 1747.085 & 63.931 & 56.807 \\
\hline
\end{tabular}
\end{table}

\subsection{Asynchronous I/O and search concurrency}
\label{sec:results-async}

\paragraph{Effect of asynchronous I/O}
The main comparisons use synchronous I/O for \texttt{base} and asynchronous I/O for the enhanced configurations.
Table~\ref{tab:exp-async} compares the two I/O modes on CAGRA-built graphs at \texttt{T40/sw2}.
Asynchronous I/O raises observed mean QPS by 2.2--4.5\% for \texttt{base}, with nearly unchanged recall and reads/query, and by 9.4--21.2\% for the tested enhanced configurations.
The smaller gains for \texttt{base} are consistent with a workload in which 40 workers already keep the SSD busy on our hardware and there is relatively little traversal work to overlap with reads.

\begin{table}[!t]
\centering
\caption{Synchronous/asynchronous I/O comparisons on CAGRA-built graphs at \texttt{T40/sw2}.
 13 interleaved runs per I/O mode (33 for qwen3\_4k, 6 for the text2image 8\,KiB variants).
 Non-I/O time/read is the sum of approximate-distance, on-disk vector-distance and other worker time divided by logical reads.
 It is listed as synchronous / asynchronous.}
\label{tab:exp-async}
\renewcommand{\arraystretch}{1.2}
\resizebox{\textwidth}{!}{\begin{tabular}{lllllll}
\textbf{Dataset} & \textbf{Method} & \textbf{L} & \shortstack[l]{\textbf{Non-I/O time}\\\textbf{($\mu$s/read)}} & \textbf{Sync. QPS} & \textbf{Async. QPS} & \textbf{QPS change} \\
\hline
sent\_enc  & \texttt{base}       & 590  & 19.2 / 20.2  & $309.0 \pm 25.5$ & $319.9 \pm 38.1$ & $+3.5\%$ \\
qwen3\_4k  & \texttt{base}       & 150  & 26.7 / 38.9  & $760.0 \pm 23.9$ & $794.4 \pm 19.3$ & $+4.5\%$ \\
text2image & \texttt{base}       & 1110 & 18.7 / 19.3  & $164.7 \pm 8.1$  & $168.3 \pm 12.3$ & $+2.2\%$ \\
bigann     & \texttt{base}       & 640  & 13.3 / 15.0  & $296.3 \pm 10.2$ & $305.2 \pm 7.1$  & $+3.0\%$ \\
\hline
sent\_enc  & \texttt{rqstarters} & 500  & 27.2 / 28.5  & $356.0 \pm 37.1$ & $389.4 \pm 38.8$ & $+9.4\%$ \\
\hline
text2image & \texttt{full8k}      & 490  & 39.8 / 47.8  & $393.7 \pm 19.4$ & $461.5 \pm 14.1$ & $+17.2\%$ \\
text2image & \texttt{rqblockdist8k} & 390 & 65.2 / 81.5 & $460.7 \pm 18.3$ & $545.1 \pm 14.6$ & $+18.3\%$ \\
text2image & \begin{tabular}[t]{@{}l@{}}\texttt{rqblockdist8k}\\\texttt{\_disksqfp16}\end{tabular} & 360 & 91.6 / 113.2 & $481.8 \pm 10.9$ & $584.1 \pm 15.4$ & $+21.2\%$ \\
\hline
\end{tabular}}
\end{table}

The larger gains for \texttt{rqstarters}, \texttt{full} and \texttt{rqblockdist} are consistent with
more CPU work being available to overlap with disk reads.
Measured non-I/O traversal time (approximate distances, on-disk vector distances and other work)
per logical read is higher for our enhanced configurations than for \texttt{base} on sent\_enc and text2image.
Thus, asynchronous I/O complements our enhancements.
We next examine how worker count and beam width affect aggregate throughput, CPU utilization, and per-query worker processing time.

\paragraph{Worker count and beam width}
\label{sec:aio-worker-count}
The main comparisons fix concurrency parameters rather than tune them separately for every method.
Follow-up experiments on CAGRA-built graphs compare \texttt{T40/sw2}, \texttt{T20/sw4} and \texttt{T10/sw8}
(Table~\ref{tab:exp-concurrency}).
All have the same nominal budget of 80 outstanding graph-read requests across workers,
but distribute it differently: more concurrent queries with less I/O work within each query,
or fewer concurrent queries with more I/O work.
All configurations in this comparison use asynchronous I/O.
We examine how this allocation affects batch throughput, CPU time per query, and query processing time.
The \texttt{T40/sw2} rows reuse the component measurements in Table~\ref{tab:exp-block-packing}.
We collected \texttt{T20/sw4} and \texttt{T10/sw8} independently and retuned \texttt{L} where needed.

\begin{table}[!t]
\centering
\caption{Selected concurrency experiments on CAGRA-built graphs at the main recall targets.
 QD is mean device queue depth. Reads denotes the number of completed block-device read I/O requests per second.
 Est. compl. delay is defined as in Table~\ref{tab:exp-block-reuse}.
 sent\_enc uses $\texttt{L}=430,430,410$ and text2image uses $\texttt{L}=360,350,340$
 for the three settings, respectively.
 bigann uses $\texttt{L}=280$ throughout and qwen3\_4k uses $\texttt{L}=130,130,120$.}
\label{tab:exp-concurrency}
\renewcommand{\arraystretch}{1.2}
\resizebox{\textwidth}{!}{\begin{tabular}{lllllllll}
\textbf{Dataset / experiment} & \textbf{T/sw} & \shortstack[l]{\textbf{Mean}\\\textbf{QPS}} & \shortstack[l]{\textbf{Mean}\\\textbf{QPT (ms)}} & \textbf{QD} & \shortstack[l]{\textbf{Reads}\\\textbf{($10^3$/s)}} & \shortstack[l]{\textbf{Est. compl.}\\\textbf{delay ($\mu$s)}} & \shortstack[l]{\textbf{I/O wait}\\\textbf{(ms/q)}} & \shortstack[l]{\textbf{CPU}\\\textbf{(ms/q)}} \\
\hline
sent\_enc / \texttt{rqblockdist4k\_diskeden7} & 40/2 & 494.7  & 80.89 & 64.5 & 193.0 & 43.0  & 52.04 & 29.41 \\
sent\_enc / \texttt{rqblockdist4k\_diskeden7} & 20/4 & 503.8  & 39.70 & 67.1 & 198.6 & 28.2  & 17.05 & 23.88 \\
sent\_enc / \texttt{rqblockdist4k\_diskeden7} & 10/8 & 455.2  & 22.13 & 61.0 & 175.8 & 53.0  & 6.07  & 16.50 \\
\hline
text2image / \texttt{rqblockdist8k\_disksqfp16} & 40/2 & 570.0 & 70.72 & 62.2 & 163.6 & 69.7  & 42.57 & 27.66 \\
text2image / \texttt{rqblockdist8k\_disksqfp16} & 20/4 & 622.2 & 32.41 & 61.4 & 175.2 & 61.9  & 10.83 & 22.30 \\
text2image / \texttt{rqblockdist8k\_disksqfp16} & 10/8 & 523.2 & 19.18 & 53.8 & 146.1 & 111.6 & 4.12  & 15.34 \\
\hline
bigann / \texttt{rqblockdist8k}              & 40/2 & 706.9  & 56.81 & 65.5 & 154.4 & 61.2  & 36.79 & 20.14 \\
bigann / \texttt{rqblockdist8k}              & 20/4 & 1130.1 & 17.57 & 46.7 & 249.9 & 93.7  & 1.60  & 16.26 \\
bigann / \texttt{rqblockdist8k}              & 10/8 & 801.8  & 12.41 & 27.4 & 182.1 & 215.9 & 0.16  & 12.31 \\
\hline
qwen3\_4k / \texttt{rqblockdist8k\_diskeden7} & 40/2 & 1324.1 & 30.52 & 70.5 & 165.7 & 28.7  & 22.34 & 8.79 \\
qwen3\_4k / \texttt{rqblockdist8k\_diskeden7} & 20/4 & 2113.1 & 9.44  & 63.6 & 273.0 & 27.0  & 1.97  & 7.87 \\
qwen3\_4k / \texttt{rqblockdist8k\_diskeden7} & 10/8 & 1895.5 & 5.26  & 44.0 & 245.1 & 84.3  & 0.19  & 5.22 \\
\hline
\end{tabular}}
\end{table}

Mean query processing time at \texttt{T20/sw4} is 31--49\% of that at \texttt{T40/sw2} across the four datasets.
On sent\_enc, for example, it falls from 80.89 to 39.70\,ms, including a drop in I/O wait from 52.04 to 17.05\,ms per query.
With half as many workers, the shorter processing time sustains a similar completion rate (494.7 versus 503.8 QPS).
Mean QPS is higher on the other three datasets, and CPU time/query is lower on all four.
The largest throughput differences, on bigann and qwen3\_4k, coincide with substantially higher device read rates.

Reducing the worker count further to \texttt{T10/sw8} reduces query processing time further,
but sacrifices throughput on every dataset.
Device queue depth and reads/s are also lower than at \texttt{T20/sw4},
suggesting that wider within-query I/O cannot fully compensate for the loss of worker-level parallelism
needed to sustain the same device I/O load.
The clearest example is bigann: mean I/O wait falls to 0.16\,ms/query, approximately 1.3\% of search time,
yet throughput decreases from 1130.1 to 801.8 QPS.
The mean number of completions reaped per iteration rises from 1.85 to 6.29,
and estimated completion delay increases from 93.7 to 215.9\,$\mu$s.
Thus, almost complete overlap of computation and I/O within a worker does not guarantee enough worker-level parallelism to keep the disk saturated.

\subsection{SSD variability and benchmark stability}
\label{sec:benchmark-stability}
We repeated the main campaigns because SSD performance varied substantially over time, both in DiskANN and in simple \texttt{fio} tests.
Table~\ref{tab:stability-ranges} shows that the selected configuration outperformed its interleaved baseline in each of the three executions for all eight dataset/graph combinations.
For CAGRA bigann, baseline mean throughput ranged from 250.8 to 287.6 QPS and \texttt{rqblockdist8k} from 662.4 to 763.1 QPS.
Despite these shifts, the within-execution speedup ranged from $2.64\times$ to $2.69\times$ (Table~\ref{tab:stability-interleaved}).

Interleaving reduces exposure to temporal variation, while repeated campaign executions sample performance at different times.
Separately collected comparisons are more exposed to device-performance changes.

\begin{table}[!t]
\centering
\caption{Mean QPS by execution for the configurations in Tables~\ref{tab:exp-best-vamana} and~\ref{tab:exp-best-cagra}.
 Each pair shows \texttt{base} $\to$ selected in the same execution. Runs are successful runs per configuration across all three executions.}
\label{tab:stability-ranges}
\renewcommand{\arraystretch}{1.2}
\small
\begin{tabular}{llrrrr}
\textbf{Dataset} & \textbf{Graph} & \textbf{Execution 1} & \textbf{Execution 2} & \textbf{Execution 3} & \textbf{Runs} \\
\hline
sent\_enc & Vamana & $303.9 \to 449.7$ & $287.6 \to 423.7$ & $297.9 \to 416.1$ & 39 \\
 & CAGRA & $319.2 \to 512.9$ & $318.6 \to 492.1$ & $321.4 \to 492.4$ & 39 \\
\hline
qwen3\_4k & Vamana & $570.0 \to 904.7$ & $547.5 \to 830.9$ & $541.4 \to 827.6$ & 60 \\
 & CAGRA & $696.7 \to 1241.9$ & $690.1 \to 1283.0$ & $750.5 \to 1447.3$ & 147 \\
\hline
text2image & Vamana & $169.4 \to 539.7$ & $158.9 \to 488.9$ & $171.9 \to 524.8$ & 39 \\
 & CAGRA & $169.0 \to 617.5$ & $163.3 \to 574.0$ & $142.8 \to 535.2$ & 39 \\
\hline
bigann & Vamana & $291.4 \to 503.9$ & $273.8 \to 485.1$ & $293.2 \to 513.9$ & 105 \\
 & CAGRA & $287.6 \to 763.1$ & $250.8 \to 662.4$ & $258.7 \to 695.3$ & 105 \\
\hline
\end{tabular}
\end{table}

\begin{table}[!t]
\centering
\caption{CAGRA bigann: 35 interleaved runs per configuration per execution.
 CV denotes the coefficient of variation. Speedup uses the unrounded means in the same execution.}
\label{tab:stability-interleaved}
\renewcommand{\arraystretch}{1.2}
\begin{tabular}{lrrrr}
\textbf{Execution} & \shortstack{\texttt{base}\\\textbf{mean QPS}} & \shortstack{\texttt{base}\\\textbf{QPS CV (\%)}} & \shortstack{\texttt{rqblockdist8k}\\\textbf{mean QPS}} & \textbf{Speedup} \\
\hline
1 & 287.6 & 9.60 & 763.1 & $2.65\times$ \\
2 & 250.8 & 8.23 & 662.4 & $2.64\times$ \\
3 & 258.7 & 8.83 & 695.3 & $2.69\times$ \\
\hline
\end{tabular}
\end{table}

\subsection{Index construction and training time}
\label{sec:build-time}
Table~\ref{tab:build-time-summary} summarizes the recorded build-stage durations across the four datasets.
The enhanced configurations reuse the same graph as \texttt{base}.
Their main additional costs are RQ encoding,
starter preparation, block assignment and disk-layout creation.

These timings indicate only the order of build durations.
Build stages ran on different nodes (Appendix~\ref{app:build-hardware}),
and some stage times include downloading required artifacts.
Partition builds ran concurrently, so their summed durations and the sum of all stages are not end-to-end elapsed times.

\begin{table}[!t]
\centering
\caption{Build duration ranges in hours across datasets and recorded configurations.
Ranges cover configurations using each stage; -- denotes an unused stage.
Graph build sums the independent partition builds.}
\label{tab:build-time-summary}
\renewcommand{\arraystretch}{1.2}
\small
\begin{tabular}{lrrrr}
 & \multicolumn{2}{c}{\textbf{Vamana}} & \multicolumn{2}{c}{\textbf{CAGRA}} \\
\textbf{Stage} & \textbf{Base} & \textbf{Enhanced} & \textbf{Base} & \textbf{Enhanced} \\
\hline
Codec training & 0.3--1.4 & $<0.1$--1.7 & 0.3--1.4 & $<0.1$--1.7 \\
Base encoding & 1.3--4.3 & 11.4--24.0 & 1.3--4.3 & 11.4--24.0 \\
Graph build (sum) & 32.8--180.3 & 32.8--180.3 & 18.3--59.5 & 18.3--59.5 \\
Partition init/merge & 1.3--4.3 & 1.3--4.3 & 0.8--5.9 & 0.8--5.9 \\
Starter training/assignment & -- & 2.2--7.8 & -- & 2.1--8.4 \\
Disk-codec training & -- & $<0.3$ & -- & $<0.3$ \\
Block assignment & -- & $<0.1$--6.1 & -- & $<0.1$--3.2 \\
Disk-layout creation & 0.1--0.7 & 0.9--4.4 & 0.5--1.5 & 0.9--3.3 \\
\hline
\end{tabular}
\end{table}

\section{Conclusion}
\label{sec:conclusion}
We evaluated DiskANN configurations that combine traversal guidance with locality-aware block access.
The configuration with RQ codes, query-dependent entry points, and asynchronous I/O reduces logical reads per query by approximately 15--44\% even with the original disk layout.
The locality-aware variants reduce reads further by caching or immediately expanding nodes fetched in the same block.

Across four datasets with up to one billion vectors, the selected configurations achieve $1.45$--$3.11\times$ the throughput of their interleaved baselines on Vamana-built graphs and $1.56$--$3.63\times$ on CAGRA-built graphs at dataset-specific recall@10 targets.
All eight selections use immediate expansion, although caching performs similarly on CAGRA qwen3\_4k.
When both methods use immediate expansion and asynchronous I/O, RQ with query-dependent entry points and batched GPU preparation achieves $1.09$--$1.87\times$ the throughput of OPQ with medoid entry points in seven supplementary CAGRA comparisons.
Larger blocks and lightweight on-disk compression support block reuse by fitting more points into each block.
Fewer reads do not guarantee higher throughput when additional transfer or computation costs offset the savings.
Overall, reducing traversal work, reusing fetched blocks, and overlapping CPU work with disk reads through asynchronous I/O are complementary ways to improve DiskANN search throughput.

\acknowledgments{This research was supported by the Ministry of Economic Development of the Russian Federation in accordance with the subsidy agreement (agreement identifier 000000C313925P4H0002; grant No 139-15-2025-012)” \\ 
The research was carried out using the infrastructure of the Shared Research Facilities «High Performance Computing and Big Data» (CKP «Informatics») of FRC CSC RAS (Moscow).}

\dataavailability{The C++ research fork is publicly available at \url{https://github.com/dvzubarev/DiskANN}. Benchmark scripts, experiment configurations, and detailed result summaries are publicly available at \url{https://github.com/dvzubarev/diskann-exps}.}

\conflictsofinterest{The authors declare no conflicts of interest.}

\bibliography{references}

%

\appendix
\setcounter{section}{0}
\section{Datasets}
\label{sec:datasets}

The datasets were chosen to cover a wide range of properties that affect ANN search performance:
for the dense datasets, base size ranges from 1M to 1B vectors, dimensionality from 128 to 4096,
and data types include uint8, float16 and float32.
The vectors also differ in how they were obtained -- hand-crafted image descriptors (SIFT, GIST),
neural image embeddings (SSN++, text2image) and text embeddings from different models
(Contriever, doc\_enc, Qwen3) -- and for text2image and sent\_enc the queries come from a different
modality or language than the base vectors.

\begin{itemize}
  \item \textbf{bigann} (also known as SIFT1B)~\cite{bigann_dataset} -- SIFT image descriptors ($D = 128$, \texttt{uint8} data).
        The last 10M vectors of the base are retained as train vectors.
  \item \textbf{text2image (t2i)}~\cite{Baranchuk2021} -- the 1B-vector dataset contains data from both textual and visual modalities.
        The database consists of image embeddings ($D = 200$, \texttt{float32}) produced by the SE-ResNeXt-101 model,
        and queries are textual embeddings produced by a variant of the DSSM model.
        This dataset is meant for maximum inner-product search (MIPS).
        We convert it to $L_2$ nearest-neighbor search using the exact spherical lift from DiskANN.
        For a base vector $x$ with $\|x\| \le 1$, the transformation is
        \[
          P(x) = \left(x, \sqrt{1 - \|x\|^2}\right).
        \]
        Unit-norm query vectors are transformed as $Q(q) = (q, 0)$.
        Training vectors are transformed the same way as queries.
        Then
        \[
          \|Q(q) - P(x)\|^2 = 2 - 2\, q \cdot x,
        \]
        so minimizing $L_2$ distance is exactly equivalent to maximizing the original inner product.
        We compute the original ground truth for MIPS, then compare it with the $L_2$ ground truth computed after the transformation.
        The transformed vectors have dimension 201.
  \item \textbf{sent\_enc} -- the dataset consists of 1B sentences from academic papers in English ($D = 768$, \texttt{float16})
        and 50k query sentences extracted from papers in Russian. All sentences are encoded with a multilingual model
        from the doc\_enc library. Vectors are $L_2$-normalized.
  \item \textbf{qwen3\_4k} -- embeddings generated by the \texttt{Qwen/Qwen3-Embedding-8B} model, which is ready for text
        retrieval without fine-tuning. 140M English sentences were encoded from parallel corpora (opus.nlpl.eu).
        Vectors are $L_2$-normalized.
        Since we lack the storage space for 1B 4096-dimensional vectors, we used approximately
        140 million qwen3\_4k base vectors. Its storage size is comparable to 1B 768-dimensional sent\_enc.
  \item \textbf{gist}~\cite{sift_gist_dataset} -- image descriptors ($D = 960$, \texttt{float32}).
  \item \textbf{contriever} -- the dataset consists of 21M 100-token text passages extracted from Wikipedia,
        embedded ($D = 768$, \texttt{float16}) using the Contriever model (BERT architecture fine-tuned specifically
        for text retrieval).
  \item \textbf{ssnpp} (SSN++)~\cite{FB_ssnpp_dataset} -- Facebook SimSearchNet++ ($D = 256$, \texttt{uint8} data) contains image embeddings
        intended for image copy detection that were generated using the SSCD model for a challenge on approximate
        nearest neighbor search.
        It is considered challenging for indexing, as the vectors are spread far apart.
  \item \textbf{20newsgroups}~\cite{20newsgroups} -- the dataset consists of 18\,000 sparse vectors with dimension 130107.
        This dataset is used for testing the performance of algorithms on high-dimensional sparse vectors.
        During the pre-preparation of the dataset, it was processed using truncated SVD (singular value decomposition).
        After this step, the vectors in the dataset are transformed into dense vectors of length 2048.
\end{itemize}

Dataset statistics are given in Table~\ref{tab:datasets}.

\begin{table}[!t]
\centering
\caption{Stat for all datasets.}
\label{tab:datasets}
\renewcommand{\arraystretch}{1.2}
\setlength{\tabcolsep}{4pt}
\begin{tabular}{lllllll}
\textbf{Dataset} & \textbf{Orig\_dtype} & \textbf{Dim} & \textbf{base\_size} & \textbf{train\_size} & \textbf{test\_size} & \textbf{gt\_topk} \\
\hline
bigann       & uint8   & 128                       & 990M  & 10M     & 10,000 & 100 \\
text2image   & float32 & 200                       & 1B    & 10M     & 50,000 & 100 \\
sent\_enc    & float16 & 768                       & 1B    & 10M     & 50,000 & 100 \\
qwen3\_4k    & float16 & 4096                      & 140M  & 10M     & 50,000 & 100 \\
gist         & float32 & 960                       & 1M    & 500,000 & 1000   & 100 \\
contriever   & float16 & 768                       & 10M   & 2M      & 10,000 & 100 \\
ssnpp        & uint8   & 256                       & 10M   & 2M      & 10,000 & 100 \\
20newsgroups & float32 & 130107-\textgreater{}2048 & 7,532 & 10,182  & 1,132  & 100 \\
\hline
\end{tabular}
\end{table}


\section{Build hardware}
\label{app:build-hardware}

Build hardware varied between steps and partition builds. Table~\ref{tab:build-hw} lists the machines
used and the build steps performed on each of them.
Partition builds (\texttt{partition\_\allowbreak build\_\allowbreak index*}) are independent and were run concurrently across
the two largest node types.
CAGRA partitions were built on GPU, using 4 A100 GPUs per node (5 on some Xeon Platinum 8462Y+ nodes for sent\_enc).
Vamana graphs were built on CPU: the monolithic bigann graph (\texttt{build\_graph}) on Xeon Gold 6338,
and the partitioned graphs on Xeon Gold 6444Y and Xeon Platinum 8462Y+ nodes.
The bigann dataset fits into memory, so its graph was built without partitioning.
The final on-disk layout (\texttt{create\_\allowbreak disc\_\allowbreak layout}) was created on the search machine.

\begin{table}[!t]
\centering
\caption{Build hardware. Steps marked with $^{q}$ were performed on this machine only for qwen3\_4k,
steps marked with $^{v}$ only for the Vamana index.}
\label{tab:build-hw}
\renewcommand{\arraystretch}{1.2}
\small
\begin{tabular}{lll>{\raggedright\arraybackslash}p{0.37\linewidth}}
\textbf{CPU} & \textbf{Cores / RAM} & \textbf{GPUs} & \textbf{Build steps} \\
\hline
Xeon Gold 6126 & \begin{tabular}[t]{@{}l@{}}24C/48T\\597.8\,GiB\end{tabular} & \begin{tabular}[t]{@{}l@{}}RTX 3090 Ti\\(24\,GiB)\end{tabular} & codec and starter centroid training, base encoding, partition init/merge, starter assignment, disk-codec training, block assignment \\
Xeon Silver 4210R & \begin{tabular}[t]{@{}l@{}}20C/40T\\754.5\,GiB\end{tabular} & \begin{tabular}[t]{@{}l@{}}RTX 4090\\(24\,GiB)\end{tabular} & codec training, base encoding, partition init/merge \\
Xeon Gold 6338 & \begin{tabular}[t]{@{}l@{}}64C/128T\\1007.2\,GiB\end{tabular} & -- & Vamana \texttt{build\_graph} (bigann), base encoding (text2image) \\
Xeon Gold 6444Y & \begin{tabular}[t]{@{}l@{}}32C/64T\\1007.5\,GiB\end{tabular} & \begin{tabular}[t]{@{}l@{}}$\le$4$\times$A100\\PCIe 40\,GB\end{tabular} & partition builds, base encoding, codec and starter centroid training$^{q}$, starter assignment$^{q,v}$ \\
Xeon Platinum 8462Y+ & \begin{tabular}[t]{@{}l@{}}64C/128T\\1007.6\,GiB\end{tabular} & \begin{tabular}[t]{@{}l@{}}$\le$5$\times$A100\\SXM4 40\,GB\end{tabular} & partition builds \\
\begin{tabular}[t]{@{}l@{}}Ryzen Threadripper\\1920X\end{tabular} & \begin{tabular}[t]{@{}l@{}}12C/24T\\125.7\,GiB\end{tabular} & \begin{tabular}[t]{@{}l@{}}RTX 3080\\(12\,GiB)\end{tabular} & disk layout creation, disk-codec training$^{q}$, block assignment$^{q,v}$ \\
\hline
\end{tabular}
\end{table}


\section{Preliminary experiments}
\label{app:preliminary}

This appendix contains the results of the preliminary experiments on smaller datasets
that motivated the choice of the graph-building algorithm, the quantizer and the search speedups
used in the main evaluation (Sections~\ref{sec:experiments} and~\ref{sec:results}).

\subsection{Comparison of different graph building algorithms}
\label{app:graphs}

\subsubsection{Graph variants}
We compare the following graph-building methods and variants.
RND denotes Relative Neighborhood Diversification. RRND is its relaxed variant.
\begin{enumerate}
  \item \texttt{hnsw}: the Faiss HNSW implementation, which inserts nodes incrementally and uses RND pruning.
  \item \texttt{nsg}: the Faiss NSG implementation, initialized from an exact $k$-NN graph built on GPU and using RND pruning.
  \item \texttt{cagra}: the cuVS CAGRA implementation, built on GPU from an approximate $k$-NN graph
        constructed using NN-descent, followed by rank-based neighbor reordering and reverse-edge addition.
        The final graph has a fixed out-degree of \texttt{R}.
  \item \texttt{cagra\_ivf}: CAGRA with IVF-PQ instead of NN-descent for approximate $k$-NN graph construction,
        used for larger datasets, including the 100M comparisons.
  \item \texttt{vamana}: the DiskANN Vamana implementation, initialized from a random graph and using
        RRND pruning with relaxation factor 1.2. After pruning, the nearest remaining candidates
        fill unused neighbor slots up to \texttt{R}.
  \item \texttt{vamana\_alpha1}: Vamana with relaxation factor 1, corresponding to RND pruning.
  \item \texttt{vamana\_unsaturated}: Vamana without filling unused neighbor slots after pruning,
        so nodes may have fewer than \texttt{R} outgoing neighbors.
\end{enumerate}

Based on the results below, we selected Vamana and CAGRA for the main experiments.
Vamana provides strong recall, while CAGRA offers much faster GPU construction with recall
on par with Vamana on most tested datasets, except contriever and ssnpp.

\subsubsection{CAGRA tuning}
CAGRA has a different set of parameters, specifically: \texttt{intermediate\_graph\_degree}, the number of iterations
of \texttt{nndescent}, or \texttt{n\_probes} (and many more IVF-related parameters) for the \texttt{cagra\_ivf} index.
We tuned \texttt{intermediate\_graph\_degree} and the \texttt{nndescent} max iterations (\texttt{R} = 64)
on contriever, sent\_enc, and text2image.

Results for contriever are quite unexpected. The best result is for the case when
\texttt{R} = \texttt{intermediate\_graph\_degree}.
It seems that only the addition of reverse links is important for the contriever dataset,
and the reordering operation (approximate pruning) has a negative effect on search performance.

\subsubsection{Results}
Index hardware: varies. Indexing was done on different nodes (see the 100M section for more details).
Search hardware: RTX 3080, Intel Xeon Gold 6126 CPU 24 cores, NVMe SSD.
The number of threads is set to the number of physical cores.
We did not use any compression method in this experiment.
The construction search queue capacity is \texttt{LB}, and the search-time queue capacity is \texttt{L}.

In Tables~\ref{tab:graphs-1m}--\ref{tab:graphs-100m}, the horizontal rule within each dataset separates
the graphs built with RND pruning (\texttt{nsg}, \texttt{hnsw}, \texttt{vamana\_alpha1}) from the rest.

\paragraph{Results on 1M base dataset}
The good recall performance improvement comes from increasing the maximum out-degree (\texttt{R}).
It is mostly noticeable up to \texttt{R} = 64 when moving from 16 $\to$ 32 $\to$ 64.
64 $\to$ 96 gives slight improvements in terms of recall.

Initial graph construction affects the performance too.
Comparing three methods with the same pruning strategy, namely \texttt{hnsw} and \texttt{vamana\_alpha1}
(random initially) and \texttt{nsg} ($k$-NN graph), \texttt{nsg} is better on all datasets.
But its superiority fades away by increasing \texttt{LB} (size of search queue at build time).
\texttt{nsg} does not benefit from increasing this parameter, whereas \texttt{hnsw} and \texttt{vamana\_alpha1}
approach the competitor in terms of recall.
For example, dataset = contriever, \texttt{R} = 64, \texttt{L} = 100 (Table~\ref{tab:graphs-lb}).

\begin{table}[!t]
\centering
\caption{Effect of \texttt{LB}, contriever, 1M, \texttt{R} = 64, \texttt{L} = 100.}
\label{tab:graphs-lb}
\renewcommand{\arraystretch}{1.2}
\begin{tabular}{lll}
\textbf{graph} & \textbf{LB} & \textbf{Recall@10} \\
\hline
nsg            & 100 & 90.79 \\
hnsw           & 100 & 83.36 \\
vamana\_alpha1 & 100 & 82.94 \\
nsg            & 300 & 90.98 \\
hnsw           & 300 & 87.80 \\
vamana\_alpha1 & 300 & 87.27 \\
\hline
\end{tabular}
\end{table}

Given that building an exact graph even for a 10M base dataset takes a very long time,
using \texttt{nsg} is not practical for datasets larger than 10M.

The RRND pruning strategy (\texttt{vamana}, \texttt{vamana\_unsaturated}) is better than RND on all datasets except ssnpp.
It is an open question whether RRND may improve recall when applied in \texttt{nsg} or \texttt{hnsw} algorithms.

There is little recall difference between \texttt{vamana\_unsaturated} and \texttt{vamana}.

Although \texttt{cagra} is built from an approximate $k$-NN graph and uses heuristics for pruning,
it shows results on par with \texttt{vamana}, except for the contriever and ssnpp datasets.
This method is remarkable for its building time, which takes a fraction of the build time of any other method.

The summary is given in Table~\ref{tab:graphs-1m} for fixed \texttt{LB} = 300, \texttt{R} = 64, and \texttt{L} = 100.

\begin{table}[!t]
\centering
\caption{Summary, 1M base dataset (\texttt{LB} = 300, R = 64, \texttt{L} = 100).}
\label{tab:graphs-1m}
\renewcommand{\arraystretch}{1.2}
\resizebox{\textwidth}{!}{\begin{tabular}{llllllll}
\textbf{Dataset} & \textbf{graph} & \textbf{Recall@10} & \textbf{QPS} & \textbf{Logical reads/q} & \textbf{Avg out-degree} & \textbf{Build sec} & \textbf{MaxResMem MiB} \\
\hline
\multirow{6}{*}{bigann} & nsg & 99.77 & 2943.10 & 107.19 & 43.4492 & 176.735870 & 4412 \\
 & hnsw & 99.53 & 2918.15 & 107.94 & 37.4046 & 65.336815 & 2890 \\
 & vamana\_alpha1 & 99.50 & 3342.65 & 106.68 & 36.0658 & 92.548103 & 2822 \\
\cline{2-8}
 & vamana & 99.87 & 2741.41 & 106.15 & 64 & 107.088219 & 2822 \\
 & cagra & 99.86 & 3149.92 & 106.31 & 64 & 24.684219 & 6086 \\
 & vamana\_unsaturated & 99.86 & 2924.01 & 105.96 & 57.8599 & 112.353813 & 2822 \\
\hline
\multirow{6}{*}{contriever} & nsg & 90.98 & 2407.83 & 103.60 & 9.48798 & 677.764099 & 11334 \\
 & hnsw & 87.80 & 2435.33 & 107.26 & 7.78067 & 392.780487 & 10212 \\
 & vamana\_alpha1 & 87.27 & 2259.50 & 104.02 & 7.7792 & 853.064819 & 10211 \\
\cline{2-8}
 & vamana & 92.80 & 2038.63 & 104.12 & 64 & 651.914734 & 10211 \\
 & vamana\_unsaturated & 92.64 & 1955.36 & 103.93 & 29.0258 & 951.527527 & 10212 \\
 & cagra & 84.05 & 1821.59 & 109.44 & 64 & 28.493401 & 14174 \\
\hline
\multirow{6}{*}{gist} & nsg & 93.14 & 1690.18 & 106.94 & 19.1808 & 796.805664 & 13190 \\
 & hnsw & 90.92 & 2204.00 & 109.08 & 18.7989 & 373.685974 & 12433 \\
 & vamana\_alpha1 & 90.53 & 2582.32 & 107.17 & 18.52 & 633.501892 & 12433 \\
\cline{2-8}
 & vamana\_unsaturated & 96.19 & 2009.82 & 106.71 & 47.3137 & 907.613770 & 12433 \\
 & vamana & 96.18 & 2416.82 & 106.72 & 64 & 683.496155 & 12433 \\
 & cagra & 93.87 & 2223.98 & 106.88 & 64 & 39.475327 & 16130 \\
\hline
\multirow{6}{*}{sent\_enc} & nsg & 94.30 & 2063.33 & 109.72 & 57.5125 & 1273.254639 & 11334 \\
 & hnsw & 93.09 & 2222.81 & 108.20 & 50.8613 & 571.218384 & 10212 \\
 & vamana\_alpha1 & 92.72 & 2087.98 & 109.88 & 49.3748 & 637.103882 & 10211 \\
\cline{2-8}
 & vamana & 94.23 & 2005.74 & 109.29 & 64 & 706.477234 & 10209 \\
 & vamana\_unsaturated & 94.06 & 1629.20 & 109.28 & 62.4332 & 718.066101 & 10212 \\
 & cagra & 93.97 & 2058.10 & 109.05 & 64 & 35.288502 & 14174 \\
\hline
\multirow{6}{*}{ssnpp} & nsg & 41.51 & 2636.20 & 111.97 & 62.7459 & 763.776550 & 5404 \\
 & hnsw & 39.77 & 2542.52 & 113.18 & 52.3543 & 388.250641 & 4369 \\
 & vamana\_alpha1 & 39.73 & 2579.37 & 111.34 & 53.9617 & 480.304169 & 4284 \\
\cline{2-8}
 & vamana & 40.27 & 2673.94 & 111.35 & 64 & 380.200928 & 4284 \\
 & vamana\_unsaturated & 40.19 & 2552.79 & 111.47 & 63.9996 & 562.108276 & 4284 \\
 & cagra & 33.45 & 2514.75 & 118.07 & 64 & 27.323891 & 6346 \\
\hline
\multirow{6}{*}{text2image} & nsg & 95.36 & 3009.55 & 112.89 & 36.1783 & 197.834488 & 4853 \\
 & hnsw & 94.56 & 2985.96 & 114.23 & 32.4194 & 89.804230 & 3821 \\
 & vamana\_alpha1 & 94.39 & 3125.15 & 110.47 & 31.5474 & 87.112511 & 3753 \\
\cline{2-8}
 & vamana & 97.03 & 2290.05 & 108.83 & 64 & 128.770462 & 3753 \\
 & cagra & 96.89 & 2852.84 & 109.63 & 64 & 27.196180 & 6364 \\
 & vamana\_unsaturated & 96.84 & 2988.80 & 108.57 & 55.5742 & 125.692276 & 3753 \\

\hline
\end{tabular}}
\end{table}

\paragraph{Results on 10M base dataset}
The summary is given in Table~\ref{tab:graphs-10m} for fixed \texttt{LB} = 300, \texttt{R} = 64, and \texttt{L} = 100.

\begin{table}[!t]
\centering
\caption{Summary, 10M base dataset (\texttt{LB} = 300, R = 64, \texttt{L} = 100).}
\label{tab:graphs-10m}
\renewcommand{\arraystretch}{1.2}
\resizebox{\textwidth}{!}{\begin{tabular}{llllllll}
\textbf{Dataset} & \textbf{graph} & \textbf{Recall@10} & \textbf{QPS} & \textbf{Logical reads/q} & \textbf{Avg out-degree} & \textbf{Build sec} & \textbf{MaxResMem MiB} \\
\hline
\multirow{5}{*}{bigann} & nsg & 99.18 & 3119.12 & 109.77 & 47.8356 & 5245.455566 & 30611 \\
 & hnsw & 98.71 & 2587.51 & 110.35 & 40.4327 & 1077.160278 & 16511 \\
 & vamana\_alpha1 & 98.49 & 3080.02 & 109.07 & 38.9212 & 1496.596680 & 13218 \\
\cline{2-8}
 & vamana & 99.42 & 3046.91 & 108.11 & 64 & 2109.296387 & 13219 \\
 & cagra & 99.10 & 2366.00 & 108.20 & 64 & 154.017166 & 53192 \\
\hline
\multirow{6}{*}{contriever} & nsg & 89.72 & 2001.85 & 115.85 & 9.87489 & 15305.350586 & 81538 \\
 & hnsw & 85.52 & 1996.24 & 114.92 & 10.6544 & 5726.358887 & 65283 \\
 & vamana\_alpha1 & 85.22 & 1699.18 & 117.00 & 10.6648 & 7280.411621 & 50229 \\
\cline{2-8}
 & vamana & 90.45 & 1707.23 & 118.69 & 64 & 8566.714844 & 50229 \\
 & cagra & 63.03 & 1458.96 & 136.48 & 64 & 240.909729 & 77593 \\
 & cagra\_ivf & 45.11 & 1589.86 & 138.92 & 64 &  &  \\
\hline
\multirow{4}{*}{ssnpp} & nsg & 30.70 & 2537.16 & 114.48 & 62.4841 & 14434.535156 & 42893 \\
 & hnsw & 29.41 & 2528.31 & 115.90 & 42.6197 & 4881.236816 & 26152 \\
 & vamana\_alpha1 & 29.37 & 2575.60 & 113.33 & 45.139 & 5171.267578 & 20597 \\
\cline{2-8}
 & vamana & 29.86 & 2517.67 & 113.95 & 64 & 5309.733398 & 20597 \\
\hline
\multirow{5}{*}{text2image} & nsg & 90.26 & 2742.80 & 118.38 & 38.8592 & 6208.894043 & 38778 \\
 & hnsw & 87.04 & 2684.66 & 124.08 & 33.9586 & 1182.914673 & 22624 \\
 & vamana\_alpha1 & 88.36 & 2901.21 & 115.26 & 33.0545 & 1501.513550 & 17866 \\
\cline{2-8}
 & vamana & 93.06 & 2687.29 & 112.49 & 64 & 2199.349121 & 17867 \\
 & cagra & 92.93 & 2130.89 & 113.73 & 64 & 166.231354 & 56306 \\

\hline
\end{tabular}}
\end{table}

\paragraph{Results on 100M base dataset}
The summary is given in Table~\ref{tab:graphs-100m} for fixed \texttt{LB} = 900, \texttt{R} = 64, and \texttt{L} = 100.
Index hardware: Vamana and HNSW were built on Xeon Silver 4210R with 20 cores. CAGRA was built on A100 80GB.
Index hardware for the bigann dataset: Xeon Gold 6338, 64 cores.

\begin{table}[!t]
\centering
\caption{Summary, 100M base dataset (\texttt{LB} = 900, R = 64, \texttt{L} = 100).}
\label{tab:graphs-100m}
\renewcommand{\arraystretch}{1.2}
\resizebox{\textwidth}{!}{\begin{tabular}{llllllll}
\textbf{Dataset} & \textbf{graph} & \textbf{Recall@10} & \textbf{QPS} & \textbf{Logical reads/q} & \textbf{Avg out-degree} & \textbf{Build sec} & \textbf{MaxResMem MiB} \\
\hline
\multirow{3}{*}{bigann} & vamana & 98.42 & 2129.45 & 112.23 & 64 & 24600.527344 & 94888 \\
 & hnsw & 97.73 & 2285.01 & 112.75 & 48.99 & 21039.187500 & 172458 \\
 & cagra\_ivf & 96.04 & 2215.15 & 112.97 & 64 & 13053.077148 & 209875 \\
\hline
\multirow{3}{*}{text2image} & cagra\_ivf & 87.49 & 1414.74 & 189.24 & 64 & 13407.846680 & 235495 \\
 & vamana & 87.25 & 792.39 & 167.62 & 64 & 71233.984375 & 126068 \\
 & hnsw & 82.84 & 1049.67 & 124.88 &  & 66387.789062 & 226819 \\
\hline
\multirow{3}{*}{sent\_enc} & vamana & 87.03 & 1243.06 & 117.61 & 64 & 392865.250000 & 336855 \\
 & cagra\_ivf & 87.01 & 1483.70 & 117.99 & 64 & 20239.968750 & 429358 \\
 & hnsw & 86.09 & 1260.13 & 118.51 & 54.77 & 300219.062500 & 649898 \\

\hline
\end{tabular}}
\end{table}


\subsection{Preliminary quantizer evaluation}
\label{app:faiss}

These experiments use Faiss v1.8.0.
GIST results are omitted because this dataset is sensitive to norm quantization and requires two bytes per norm,
rather than the one-byte norm quantizer used here.

\subsubsection{The 36-byte experiment group}
\label{sec:faiss-36b}
The following list gives the tested Faiss factory strings and their results.
RQ and LSQ variants include one byte for the quantized norm.
\begin{itemize}
  \item \texttt{PQ32x8np}: plain PQ, 32 bytes per vector, used as the baseline in these preliminary experiments.
  \item \texttt{PQ24x12np}: PQ with larger codebooks, 36 bytes per vector.
        The effect of a larger codebook holds true on the contriever dataset
        (it is impossible to train this codec on bigann and ssnpp).
        It improves recall@10 by up to 10\% on contriever.
        Also, on the contriever dataset it achieves better QPS at the same recall level.
        The main bottleneck when increasing the codebook size is the computation of distances between the query vector
        and the codebooks ($1 \times 256$ vs.\ $1 \times 4096$ in this case).
        It can be seen from the drastically increased CPU usage.
        On the other hand, this kind of operation may be sped up by leveraging a GPU device.
  \item \texttt{PQ16x12np}: 24 bytes per vector.
        Performance is on par with \texttt{PQ32x8np}, but it achieves better compression.
        It may also be sped up using a GPU.
  \item \texttt{RQ32x8\_Nqint8}: residual quantization, 33 bytes per vector.
        This additive quantizer sums full-dimensional codewords rather than concatenating subvector codewords.
        It achieves one of the best recall@10 values among the codecs.
        It also shows better QPS at the same recall level on the contriever dataset, due to decreasing the number of
        disk accesses needed to achieve a given recall level.
        It is possible to speed up this codec using a GPU, since precomputing distances between queries and centroids
        is one matrix multiplication. For greater speedup, it is required to batch queries.
  \item \texttt{RQ24x12\_Nqint8}, \texttt{RQ16x12\_Nqint8}: RQ with larger codebooks,
        using 37 and 25 bytes per vector, respectively.
        Results are consistent with the PQ codec.
        The main difference is that these variations are significantly more CPU intensive.
        This can be optimized by batching queries.
  \item \texttt{LSQ32x8\_Nqint8}: local search quantization, an additive quantizer using 33 bytes per vector.
        Training and encoding are substantially more expensive than for RQ, while recall is comparable in this experiment group.
  \item \texttt{PRQ4x8x8\_Nqint8}: product residual quantization, 33 bytes per vector.
        The vector is split into four parts, with RQ applied to each part.
        The recall level is in the middle between PQ32 and RQ32.
        It also shows better QPS for the same recall level on the contriever dataset.
        CPU usage is moderate in comparison with the RQ codec.
  \item \texttt{PLSQ4x8x8\_Nqint8}: product local search quantization, 33 bytes per vector.
        Recall is on par with PRQ,
        but the usage of LSQ leads to longer training/encoding times.
\end{itemize}

\subsubsection{The 17-byte experiment group}
\label{sec:faiss-17b}
The following codecs were tested, using 16 bytes per vector for PQ and 17 bytes for the additive quantizers:
\begin{itemize}
  \item \texttt{PQ16x8np}
  \item \texttt{RQ16x8\_Nqint8}
  \item \texttt{LSQ16x8\_Nqint8}
  \item \texttt{PRQ4x4x8\_Nqint8}
  \item \texttt{PLSQ4x4x8\_Nqint8}
\end{itemize}
Results are mostly consistent with the 36-byte experiment group.
The most notable difference is that LSQ is better than RQ on the contriever dataset.
Also, in terms of QPS, both LSQ and RQ are better than PQ for the same recall level on the contriever dataset.

\subsubsection{Training/encoding time}
Hardware: Xeon Gold 6126, 24 threads. AVX2/AVX-512 optimizations were enabled.
The training dataset contains 100k vectors. The encoding dataset contains 1M vectors.
Codec training and encoding times are given in Table~\ref{tab:faiss-train}.

\begin{table}[!t]
\centering
\caption{Training (Train) and encoding (EncTime) time, seconds. The upper group contains the 36-byte experiments,
the lower group the 17-byte experiments. ``--'': \texttt{PQ24x12np} cannot be trained on bigann and ssnpp.}
\label{tab:faiss-train}
\renewcommand{\arraystretch}{1.2}
\resizebox{\textwidth}{!}{\begin{tabular}{lllllll}
  & \multicolumn{2}{l}{\textbf{bigann}} & \multicolumn{2}{l}{\textbf{contriever}} & \multicolumn{2}{l}{\textbf{ssnpp}} \\
\cline{2-3}\cline{4-5}\cline{6-7}
\textbf{Codec} & \textbf{Train (s)} & \textbf{EncTime (s)} & \textbf{Train (s)} & \textbf{EncTime (s)} & \textbf{Train (s)} & \textbf{EncTime (s)} \\
\hline
\texttt{PQ32x8np} & 3.023 & 3.22 & 6.210 & 4.185 & 5.478 & 3.641 \\
\texttt{PQ24x12np} & -- & -- & 15.915 & 52.630 & -- & -- \\
\texttt{PQ16x12np} & 4.18 & 20.941 & 23.683 & 21.229 & 7.352 & 22.268 \\
\texttt{RQ32x8\_Nqint8} & 101.643 & 36.869 & 168.753 & 85.837 & 67.252 & 47.975 \\
\texttt{RQ24x12\_Nqint8} & 264.029 & 97.590 & 868.898 & 343.367 & 397.141 & 143.568 \\
\texttt{RQ16x12\_Nqint8} & 170.844 & 63.952 & 570.654 & 227.827 & 258.453 & 95.597 \\
\texttt{LSQ32x8\_Nqint8} & 1791.234 & 1809.406 & 1808.013 & 1833.089 & 1753.363 & 1918.086 \\
\texttt{PRQ4x8x8\_Nqint8} & 25.511 & 30.384 & 57.892 & 50.664 & 32.844 & 33.647 \\
\texttt{PLSQ4x8x8\_Nqint8} & 355.876 & 392.378 & 373.034 & 394.123 & 342.381 & 368.918 \\
\hline
\texttt{PQ16x8np} & 3.783 & 2.291 & 5.474 & 2.518 & 3.988 & 1.516 \\
\texttt{RQ16x8\_Nqint8} & 21.745 & 20.727 & 82.754 & 44.557 & 34.426 & 26.197 \\
\texttt{LSQ16x8\_Nqint8} & 304.920 & 360.863 & 347.028 & 334.736 & 324.130 & 371.141 \\
\texttt{PRQ4x4x8\_Nqint8} & 13.501 & 15.018 & 28.672 & 30.001 & 16.706 & 18.626 \\
\texttt{PLSQ4x4x8\_Nqint8} & 119.448 & 119.408 & 131.413 & 115.583 & 119.597 & 117.89 \\
\hline
\end{tabular}}
\end{table}

\subsubsection{Comparison of RQ and PQ at comparable recall}
\label{sec:faiss-rq-pq}
Fixed parameters: training size = 500k vectors, graph building algorithm = Vamana, \texttt{LB} = 300, R = 64.
Every search was performed 3 times, and the result with the minimum QPS was kept as the final result.
Recall@10 is used for evaluation.
The \texttt{L} parameter is varied at search time to compare methods at comparable recall levels.

RQ reduces disk reads in most tested configurations (Table~\ref{tab:faiss-rq-pq}).
The exception is text2image with 42 code bytes, where RQ requires more reads than PQ.
These searches prepare one query at a time on the CPU. RQ's lower read count does not always translate into higher QPS.
These comparisons use plain PQ, not OPQ. RQ also uses one additional byte per vector for the quantized norm.

\begin{table}[!t]
\centering
\caption{Comparison of RQ and plain PQ at comparable recall@10, 1M vectors.
RQ code sizes include one additional byte for the quantized norm.}
\label{tab:faiss-rq-pq}
\small
\setlength{\tabcolsep}{4pt}
\begin{tabular}{@{}lrrrrrrr@{}}
\toprule
 & & \multicolumn{2}{c}{\textbf{Code size (bytes)}} & \multicolumn{2}{c}{\textbf{Logical reads/q}} & \multicolumn{2}{c}{\textbf{QPS}} \\
\cmidrule(lr){3-4}\cmidrule(lr){5-6}\cmidrule(lr){7-8}
\textbf{Dataset} & \textbf{Recall@10 (\%)} & \textbf{PQ} & \textbf{RQ} & \textbf{PQ} & \textbf{RQ} & \textbf{PQ} & \textbf{RQ} \\
\midrule
bigann     & 98   & 16 & 17 & 102 & 76  & 2308 & 3281 \\
           & 99.5 & 32 & 33 & 77  & 71  & 3169 & 3620 \\
\addlinespace[2pt]
contriever & 52   & 32 & 33 & 115 & 52  & 2123 & 3390 \\
           & 63   & 64 & 65 & 113 & 37  & 2227 & 2460 \\
           & 88   & 96 & 97 & 106 & 80  & 2326 & 1324 \\
\addlinespace[2pt]
sent\_enc  & 83   & 32 & 33 & 107 & 77  & 2382 & 2631 \\
           & 91   & 64 & 65 & 111 & 96  & 2383 & 1538 \\
\addlinespace[2pt]
text2image & 81   & 42 & 43 & 105 & 110 & 2364 & 2240 \\
           & 94   & 70 & 71 & 110 & 99  & 2321 & 2103 \\
\bottomrule
\end{tabular}
\end{table}

\subsubsection{RQ search with batched query preparation}
Table~\ref{tab:faiss-rq-batched} revisits the nine RQ operating points in Table~\ref{tab:faiss-rq-pq}, keeping the codec and search-list size $L$ fixed.
The batched implementation prepares lookup tables on the GPU for 256 queries at a time; 24 CPU search threads traverse the graph using unpacked codes.
As in the preceding table, we report the minimum QPS of three runs.

Recall@10 is unchanged to two decimal places, and logical reads differ by less than one per query.
Throughput changes little on bigann, whereas on contriever with 65-byte codes it rises from 2460 to 6578 QPS.
The difference is in how the implementation prepares queries and scores candidates, not in a shorter traversal.

\begin{table}[!t]
\centering
\caption{Batched RQ search on 1M vectors ($B=256$). Plain RQ throughput is repeated from Table~\ref{tab:faiss-rq-pq}; recall and logical reads are for the batched configuration. RQ bytes include the norm. Both sent\_enc comparisons use the earlier dataset version.}
\label{tab:faiss-rq-batched}
\small
\setlength{\tabcolsep}{4pt}
\begin{tabular}{lrrrrr}
\textbf{Dataset} & \textbf{RQ bytes} & \textbf{Recall@10 (\%)} & \textbf{Logical reads/q} & \textbf{Plain RQ QPS} & \textbf{Batched RQ QPS} \\
\hline
bigann     & 17 & 98.17 & 75.81  & 3281 & 3294 \\
bigann     & 33 & 99.52 & 70.78  & 3620 & 3578 \\
contriever & 33 & 52.11 & 52.31  & 3390 & 4828 \\
contriever & 65 & 62.87 & 36.81  & 2460 & 6578 \\
contriever & 97 & 88.02 & 79.75  & 1324 & 3117 \\
sent\_enc  & 33 & 82.94 & 76.73  & 2631 & 3414 \\
sent\_enc  & 65 & 91.03 & 95.56  & 1538 & 2655 \\
text2image & 43 & 81.27 & 110.17 & 2240 & 2324 \\
text2image & 71 & 93.94 & 99.16  & 2103 & 2424 \\
\hline
\end{tabular}
\end{table}


\subsection{Query-dependent selection of entry points: experiments}
\label{app:starters}

\subsubsection{Comparison with baseline}
These comparisons use the same centroid-based entry-point selection as Section~\ref{sec:starters},
but with the older, non-batched assignment method (\texttt{nns}).
It collects nearest base points globally for each centroid, then processes centroids sequentially,
selecting starters in distance order with optional pruning, without using graph adjacency.
Query-time entry-point selection is unchanged. The baseline starts from the medoid.
No vector compression was used during search, all search vectors were stored uncompressed in memory.

Index-building hardware varied. Indexing was performed on different nodes (see the 100M section).
Search hardware: RTX 3090 Ti, Intel Xeon Gold 6126 (24 CPU cores), NVMe SSD.
The number of threads was set to the number of physical cores.

Unless noted otherwise for 100M text2image, all base sizes used:
no starter pruning, \texttt{Cr} = 64, \texttt{Ck} = 10, \texttt{max\_cands} = 512.

Recall@10 is used for evaluation.
The search-time \texttt{L} parameter is varied to compare methods at similar recall levels.
The relevant benefit is fewer disk reads at a target final recall.

\paragraph{1M}
Fixed parameters: train\_size = 1M, \texttt{LB} = 300, R = 64, batch size = 256, \texttt{Cn} = 20k.

\begin{table}[!t]
\centering
\caption{1M.}
\label{tab:starters-1m}
\small
\setlength{\tabcolsep}{4pt}
\begin{tabular}{@{}llrrrrrr@{}}
\toprule
 & & & \multicolumn{2}{c}{\textbf{Logical reads/q}} & \multicolumn{2}{c}{\textbf{QPS}} & \\
\cmidrule(lr){4-5}\cmidrule(lr){6-7}
\textbf{Dataset} & \textbf{Graph} & \textbf{Recall@10 (\%)} & \textbf{Base} & \textbf{Starters} & \textbf{Base} & \textbf{Starters} & \textbf{QPS gain} \\
\midrule
bigann     & Vamana & 99.5 & 66  & 55 & 4849 & 5748 & +18\%   \\
           & CAGRA  & 99.5 & 71  & 59 & 4439 & 5257 & +18\%   \\
\addlinespace[2pt]
gist       & Vamana & 95   & 92  & 75 & 2016 & 2250 & +11.6\% \\
           & CAGRA  & 93.7 & 107 & 81 & 1732 & 2107 & +21.6\% \\
\addlinespace[2pt]
contriever & Vamana & 92.5 & 99  & 55 & 2211 & 3704 & +67.5\% \\
           & CAGRA  & 83.5 & 104 & 25 & 2153 & 7598 & +252\%  \\
\addlinespace[2pt]
sent\_enc  & Vamana & 91   & 75  & 50 & 2992 & 3986 & +33\%   \\
           & CAGRA  & 91   & 84  & 56 & 2601 & 3590 & +38\%   \\
\addlinespace[2pt]
text2image & Vamana & 95   & 74  & 41 & 4026 & 7133 & +77\%   \\
           & CAGRA  & 95   & 79  & 46 & 3578 & 5899 & +64\%   \\
\bottomrule
\end{tabular}
\end{table}

\paragraph{10M}
Fixed parameters: train\_size = 5M, \texttt{LB} = 600, R = 64, batch size = 256, \texttt{Cn} = 40k.

\begin{table}[!t]
\centering
\caption{10M. For contriever, the CAGRA baseline had low recall.}
\label{tab:starters-10m}
\small
\setlength{\tabcolsep}{4pt}
\begin{tabular}{@{}llrrrrrr@{}}
\toprule
 & & & \multicolumn{2}{c}{\textbf{Logical reads/q}} & \multicolumn{2}{c}{\textbf{QPS}} & \\
\cmidrule(lr){4-5}\cmidrule(lr){6-7}
\textbf{Dataset} & \textbf{Graph} & \textbf{Recall@10 (\%)} & \textbf{Base} & \textbf{Starters} & \textbf{Base} & \textbf{Starters} & \textbf{QPS gain} \\
\midrule
bigann     & Vamana & 99 & 88  & 74 & 3506 & 4052 & +15\%  \\
           & CAGRA  & 99 & 103 & 85 & 2333 & 2772 & +18\%  \\
\addlinespace[2pt]
contriever & Vamana & 90 & 108 & 41 & 1487 & 3953 & +165\% \\
\addlinespace[2pt]
sent\_enc  & Vamana & 90 & 107 & 81 & 1753 & 2204 & +25\%  \\
           & CAGRA  & 88 & 112 & 81 & 1569 & 2021 & +28\%  \\
\addlinespace[2pt]
text2image & Vamana & 93 & 102 & 61 & 2361 & 3782 & +60\%  \\
           & CAGRA  & 93 & 113 & 71 & 1916 & 2970 & +55\%  \\
\bottomrule
\end{tabular}
\end{table}

\paragraph{100M}
Fixed parameters: train\_size = 9M, \texttt{LB} = 900, R = 64, batch size = 256, \texttt{Cn} = 80k.
Starter pruning was enabled for text2image.

CAGRA index: the $k$-NN graph was built with IVF-PQ (\texttt{nlists} = 10k, \texttt{nprobes} = 100).
PQ dimensions: bigann -- 64, sent\_enc -- 96, text2image -- 128.

Index-building hardware: Vamana used 20 CPU cores. CAGRA used an A100 80GB GPU.

Index-building CPU for bigann: Xeon Gold 6338 (64 cores).

\begin{table}[!t]
\centering
\caption{100M.}
\label{tab:starters-100m}
\small
\setlength{\tabcolsep}{4pt}
\begin{tabular}{@{}llrrrrrr@{}}
\toprule
 & & & \multicolumn{2}{c}{\textbf{Logical reads/q}} & \multicolumn{2}{c}{\textbf{QPS}} & \\
\cmidrule(lr){4-5}\cmidrule(lr){6-7}
\textbf{Dataset} & \textbf{Graph} & \textbf{Recall@10 (\%)} & \textbf{Base} & \textbf{Starters} & \textbf{Base} & \textbf{Starters} & \textbf{QPS gain} \\
\midrule
bigann     & Vamana & 97.4 & 88  & 75  & 2682 & 3100 & +15\% \\
           & CAGRA  & 96   & 113 & 100 & 2215 & 2422 & +9\%  \\
\addlinespace[2pt]
sent\_enc  & Vamana & 86.5 & 113 & 86  & 1275 & 1558 & +22\% \\
           & CAGRA  & 86.5 & 118 & 92  & 1193 & 1310 & +10\% \\
\addlinespace[2pt]
text2image & Vamana & 87   & 167 & 116 & 1412 & 1885 & +33\% \\
\bottomrule
\end{tabular}
\end{table}



\end{document}